\pdfoutput=1
\documentclass[reprint,amsmath,amssymb,aps,prd,superscriptaddress,floatfix,longbibliography]{revtex4-2}
\usepackage{graphicx,bm,slashed}
\usepackage{silence}
\usepackage[colorlinks=true,linkcolor=blue,citecolor=blue,urlcolor=blue]{hyperref}
\usepackage{orcidlink}
\newcommand{\orcid}[1]{\orcidlink{#1}}
\graphicspath{{figures/}}
\newcommand{\ds}{D^{*0}D^{*0}}
\newcommand{\Mmat}{\mathcal M}

\begin{document}

\title{Short-range interactions between heavy-light mesons probed by femtoscopy}

\author{Isabela Maietto Silverio\,\orcid{0000-0003-3852-0266}}
\email{isabela.maietto@unesp.br}
\affiliation{Instituto de F\'{\i}sica Te\'orica, Universidade Estadual Paulista,
Rua Dr. Bento Teobaldo Ferraz, 271 - Bloco II, 01140-070 S\~ao Paulo, SP, Brazil}

\author{Gast\~ao Krein\,\orcid{0000-0003-1713-8578}}
\email{gastao.krein@unesp.br}
\affiliation{Instituto de F\'{\i}sica Te\'orica, Universidade Estadual Paulista,
Rua Dr. Bento Teobaldo Ferraz, 271 - Bloco II, 01140-070 S\~ao Paulo, SP, Brazil}

\author{Hong-Hao Ma\,
\orcid{0000-0003-4836-3655}}
\email{honghao.ma@unesp.br}
\affiliation{Instituto de F\'{\i}sica Te\'orica, Universidade Estadual Paulista,
Rua Dr. Bento Teobaldo Ferraz, 271 - Bloco II, 01140-070 S\~ao Paulo, SP, Brazil}
\affiliation{Department of Physics, Guangxi Normal University,
Guilin 541004, People's Republic of China}

\author{Sandra S. Padula\,\orcid{0000-0003-3071-0559}}
\email{sandra.s.padula@unesp.br}
\affiliation{Instituto de F\'{\i}sica Te\'orica, Universidade Estadual Paulista,
Rua Dr. Bento Teobaldo Ferraz, 271 - Bloco II, 01140-070 S\~ao Paulo, SP, Brazil}

\begin{abstract}
We study the short-range interaction between heavy-light mesons in isovector channels without valence quark-antiquark annihilation and explore its manifestations in femtoscopic momentum correlations. The leading contact interactions for $D^0D^0$, $K^0K^0$, and $D^{*0}D^{*0}$ pairs are obtained by matching to a constituent-quark-interchange potential, with no new quark-model parameters. In the charmed-meson pairs, the repulsion is dominated by the color-magnetic interaction between the light constituents, which survives in the heavy-quark limit of the model. For $K^0K^0$, the mixed light-strange contribution dominates the contact strength, but the smaller reduced mass weakens its effect on scattering. Including a two-pion-exchange contribution for $D^0D^0$, we obtain a scattering length of $0.246~\mathrm{fm}$, in agreement with a recent lattice QCD determination without fitting to it. The contact-only $K^0K^0$ scattering length is $0.156~\mathrm{fm}$. For $D^{*0}D^{*0}$, one-pion exchange is included in the $I(J^P)=1(0^+)$ channel, with tensor coupling between the ${}^1S_0$ and ${}^5D_0$ waves; other total-angular-momentum channels are treated as noninteracting. The contact repulsion dominates over the pion-exchange attraction, yielding a scattering length of $0.205~\mathrm{fm}$, with a small correction from tensor mixing. At low relative momentum, the calculated correlations are suppressed relative to quantum statistics alone, particularly for compact emission sources, and the suppression persists under the cutoff variations considered. These results provide predictions against which future femtoscopic measurements can test the short-range dynamics, subject to the uncertainties in the interaction and emission source.
\end{abstract}

\maketitle

\section{Introduction}
\label{sec:intro}

Understanding the microscopic origin of short-range hadron-hadron interactions remains a central problem in low-energy QCD. At small interhadron separations, the interaction is governed by quark and gluon dynamics and by the antisymmetry constraints on the quark wave function. In hadronic effective field theory, contact operators parameterize short-distance dynamics that are not explicitly resolved. Symmetries restrict their form but typically leave their coefficients undetermined. Heavy–light mesons provide a suitable system for investigating the underlying mechanisms, as differences in the masses and spins of their constituents facilitate the isolation of these mechanisms.

Constituent-quark models attribute short-range hadron scattering to quark interchange combined with one-gluon exchange~\cite{DiasdeDeus:1978gv,Ribeiro:1978gx,Oka:1980ax,BarnesSwanson1992,BarnesSwansonWeinstein1992,Hadjimichef1998,Valcarce:2005em}. Lattice calculations provide qualitative support. In quenched two-color QCD, Takahashi and Kanada-En'yo~\cite{TakahashiKanadaEnyo2010} found that the repulsive core between identical scalar diquarks vanished when quark-exchange contributions were removed. The repulsion increased as the quark mass decreased, consistent with a growing color-magnetic contribution from one-gluon exchange. At the flavor-$SU(3)$ symmetric point in three-flavor dynamical lattice QCD, the HAL QCD Collaboration~\cite{Inoue2010} reported a strong spin-flavor dependence of the short-range baryon–baryon potential, as expected from quark-level Pauli blocking. While these studies involve different systems, they motivate examining quark interchange and color-spin dynamics in heavy-light meson scattering.

Channels without valence quark-antiquark annihilation provide a clean setting for isolating quark-exchange effects. Examples include $KN$ and $\bar{D}N$, where both hadrons contain light quarks rather than a light quark and its antiquark. Microscopic studies of $\bar{D}N$ have combined short-distance quark-gluon dynamics with meson exchange, using $KN$ as a benchmark~\cite{HaidenbauerKrein2007,FontouraKreinVizcarra2013}. The ALICE Collaboration later measured momentum correlations for $pD^-$ pairs and charge conjugates~\cite{ALICEpD2022}, highlighting the absence of annihilation-driven couplings to lower-lying meson--baryon channels. Comparisons with microscopic models were inconclusive at current precision.

The observation of exotic hadrons near open-charm thresholds has renewed interest in low-energy interactions involving $D$ and $D^*$ mesons and in the possibility that these hadrons are hadronic molecules~\cite{Guo2018}. In~hidden-charm mesons, a valence quark and a valence antiquark from a meson–antimeson pair can annihilate if they have the same flavor. Same-sign charmed-meson pairs instead contain two light antiquarks (or two light quarks in the charge-conjugate systems), so valence annihilation is absent. On the other hand, the absence of annihilation does not imply repulsion: LHCb’s $T_{cc}(3875)^+$ demonstrates attraction in the isoscalar $DD^*$ channel~\cite{LHCb2022}. Molecular interpretations of $D^*D^*$ systems have also been explored with vector-meson interactions and one-boson-exchange models~\cite{Molina2010,Dai2022,Li2013}. In the present work, we focus on the short-range interaction in isovector channels of identical charmed mesons. Lattice QCD calculations of $DD$ and $DD^*$ interactions~\cite{Ikeda2014,Chen2022}, including a recent isovector $DD$ scattering length determination~\cite{ShiDD2026}, indicate repulsion in these channels.

We study $D^0D^0$ and $\ds$ scattering and determine the leading four-meson contact interactions in heavy-meson effective field theory~\cite{AlFiky2006,WangMeng2023} by matching to the low-momentum limit of a constituent-quark-interchange potential. The calculation extends our earlier quark-model analysis of $D^0D^0$ correlations~\cite{Silverio2022}. The constituent-quark interaction uses the same parameters as in previous work; no parameters are introduced or retuned to reproduce low-energy scattering observables. For $D^0D^0$ we also include two-pion exchange, since diagonal one-pion exchange is forbidden, and for $\ds$ we include one-pion exchange. The latter is fixed by heavy-quark spin and chiral symmetries~\cite{IsgurWise1989,Neubert1994,Wise1992,BurdmanDonoghue1992,Yan1992,Casalbuoni1997} and generates a tensor force that mixes partial waves~\cite{Ohkoda2012}. We also apply the same matching strategy to $K^0K^0$. While the strange quark is not heavy enough for a controlled heavy-quark expansion, the kaon pair provides a useful reference for separating constituent-mass effects on the short-range interaction from reduced-mass effects on the scattering amplitude. The resulting contact strengths are therefore model estimates of the low-energy constants.

Because scattering experiments with short-lived charmed mesons are not feasible, femtoscopy provides an experimental handle on these interactions. Momentum correlations of hadrons produced in high-energy collisions are sensitive to final-state interactions~\cite{Lednicky1982,Wiedemann1999,Lisa2005,Lednicky2006}. In the Koonin-Pratt formalism~\cite{Koonin1977,Pratt1986}, the correlation function is the source average of the squared relative scattering wave function. Smaller emission sources increase sensitivity to the interaction at short distances. The split between contact terms and resolved meson-exchange contributions depends on the regularization and matching procedure, so femtoscopy primarily tests short-range models through their correlation-function predictions rather than by determining a contact constant in a scheme-independent way.

Measurements at the Large Hadron Collider (LHC) have established femtoscopy as a probe of hadronic interactions~\cite{ALICE2020}, including those of open-charm hadrons with nucleons and light mesons~\cite{ALICEpD2022,ALICECharm2024}. Correlation functions of heavy-meson pairs have also been investigated in connection with near-threshold states, such as the $T_{cc}(3875)^+$ and hidden-charm candidates~\cite{Kamiya2022,Vidana2023,Albaladejo2025,Ge2026,Shi2026}. Recent calculations have extended these studies to heavy-ion collisions and a wider range of charmed-hadron pairs~\cite{Zhao2026,YuanLiu2026}. In this work, we use correlation functions to investigate their sensitivity to short-range interactions in the selected isovector channels. For the vector pair $\ds$, we restrict the strong interaction to the $J^P=0^+$ channel and examine tensor coupling between the ${}^1S_0$ and ${}^5D_0$ waves. We solve the momentum-space Lippmann-Schwinger equation and retain the regular scattering wave functions in the source integral, including their behavior at small separations~\cite{Mihaylov2018,Haidenbauer2019,Murase2025,MuraseRegularized2025,LiuXie2026}. A complete description of unpolarized vector-meson correlations would additionally require the interactions in other allowed spin channels and possible couplings to other meson pairs.

The present work is organized as follows. In Sec.~\ref{sec:dd}, we present the formalism and the results for $D^0D^0$. In Sec.~\ref{sec:kk}, we extend the quark-model contact interaction to $K^0K^0$. In Sec.~\ref{sec:model}, we turn to $\ds$ and introduce the $\{{}^1S_0, {}^5D_0\}$ partial-wave basis, the contact potential and the one-pion-exchange potential. The coupled-channel Lippmann-Schwinger equation and the Koonin-Pratt correlation formalism for identical spin-one bosons are presented in Sec.~\ref{sec:formalism}. We present the numerical results and discussion for $\ds$ in Sec.~\ref{sec:results} and summarize our results in Sec.~\ref{sec:summary}. The constituent-quark-interchange potentials are given in the Appendix.

\section{\texorpdfstring{$D^0D^0$ Correlation Function}{D0D0 Correlation Function}}
\label{sec:dd}

\subsection{Koonin-Pratt formula and effective-range expansion}
\label{sec:ddkp}

In the equal-time Koonin-Pratt formalism~\cite{Koonin1977,Pratt1986,Wiedemann1999}, the two-particle correlation function is
\begin{equation}
 C(k) \simeq \int d^3r\,S(r)\,|\Psi(\bm{r}, \bm{k})|^2,\label{eq:KP}
\end{equation}
where $\Psi$ is the two-particle wave function at relative momentum $k$ and $S(r)$ is a static spherical Gaussian source,
\begin{equation}
 S(r) = \frac{1}{(4\pi R^2)^{3/2}}\exp\!\left(-\frac{r^2}{4R^2}\right),\qquad
 \int d^3r\,S(r) = 1.\label{eq:source}
\end{equation}
Here $R$ is the single-particle Gaussian source radius. For identical spin-zero bosons, quantum statistics alone gives
\begin{equation}
 C_{\mathrm{QS}}^{DD}(k; R) = 1 + e^{-4k^2R^2}.\label{eq:DDQS}
\end{equation}
When only the $S$-wave part of the wave function is affected by the interaction, the strong-interaction contribution is
\begin{equation}
 C_{\mathrm{SI}}^{DD}(k; R) = 1 + 2\int d^3r\,S(r)\left[|\psi_0(k, r)|^2 - j_0^2(kr)\right],\label{eq:DDSI}
\end{equation}
where $\psi_0(k, r)$ is the scattered $S$-wave function and $j_0$ is the spherical Bessel function. The total correlation function is $C_{\mathrm{tot}}^{DD} = C_{\mathrm{QS}}^{DD} + C_{\mathrm{SI}}^{DD} - 1$.
Note that $C_{\mathrm{SI}}^{DD}$ equals one without interaction, whereas the shift $C_{\mathrm{SI}}$ defined for the vector pair in Eq.~\eqref{eq:SI} equals zero.

At low momentum, the $S$-wave scattering amplitude is given by the effective-range expansion,
\begin{align}
 f_0(k) &= \left( k\cot\delta_0(k) - ik \right)^{-1}\nonumber\\
 &\simeq \left(-\frac{1}{a_0} + \frac{1}{2}r_0k^2 - ik\right)^{-1},\qquad k \to 0,\label{eq:DDERE}
\end{align}
where $a_0$ is the scattering length and $r_0$ is the effective range. These parameters indicate the type of interaction felt by the pair and whether bound states are possible.

\subsection{Effective Lagrangian and interaction potentials}
\label{sec:hqet}

The $D$ meson is composed of a light quark and a heavy charm quark, and its interactions can be derived using heavy-quark effective theory (HQET)~\cite{ManoharWise2000,Wise1992,Casalbuoni1997}. The vector field $P_a^{*Q}$ and the pseudoscalar field $P_a^Q$ are combined in the multiplet
\begin{equation}
 H_a^Q(x) = \frac{1 + \slashed{v}}{2}\left[\slashed{P}_a^{*Q}(x) - P_a^Q(x)\gamma_5\right],\label{eq:Hfield}
\end{equation}
where $Q$ is the heavy quark, $a$ is the light-quark index, and $v$ is the hadron velocity with $v^2 = 1$. For the charm quark, $P_a^c = (D^0, D^+)$, and similarly for the vector field. The conjugate field is
\begin{equation}
 \bar{H}_a^Q(x) = \gamma^0 H_a^{Q\dagger}(x)\gamma^0 = \left[\slashed{P}_a^{*Q\dagger}(x) + P_a^{Q\dagger}(x)\gamma_5\right]\frac{1 + \slashed{v}}{2}.
\end{equation}
The Lagrangian contains a term with two heavy-meson fields~\cite{AlFiky2006},
\begin{multline}
 \mathcal{L}_{2H} = -i\,\mathrm{Tr}\left[\bar{H}^Q(v \cdot D)H^Q\right] - \frac{1}{2m_D}\mathrm{Tr}\left[\bar{H}^Q\bm{D}^2H^Q\right]\\
 + \frac{\lambda_2}{M}\mathrm{Tr}\left[\bar{H}^Q\sigma^{\mu\nu}H^Q\sigma_{\mu\nu}\right],\label{eq:L2H}
\end{multline}
where $\lambda_2/M = -\Delta/8$, with $\Delta = m_{D^*} - m_D$. The covariant derivative is $D^\mu_{ab} = \partial^\mu\delta_{ab} + i\left[\frac{i}{2}(\xi^\dagger\partial^\mu\xi + \xi\partial^\mu\xi^\dagger)\right]_{ab}$, where $\xi = \exp[i\phi/(2f_\phi)]$ contains the pion field matrix $\phi$~\cite{SchererSchindler2012}.
The pion part of the first term gives the interaction between the heavy mesons and the pions,
\begin{equation}
 \mathcal{L}_{H\phi} = \frac{i}{2}\mathrm{Tr}\left[\bar{H}^Q\left(\xi^\dagger v \cdot \partial\xi + \xi v \cdot \partial\xi^\dagger\right)H^Q\right].\label{eq:LHphi}
\end{equation}
At lowest order, the interaction between two $D^0$ mesons is described by four-meson operators that respect the symmetries of the theory~\cite{AlFiky2006},
\begin{equation}
 \mathcal{L}_{4H} = C_i\,\mathrm{Tr}\left[\bar{H}^QH^Q\hat{\mathcal{O}}\right]\mathrm{Tr}\left[H^Q\bar{H}^Q\hat{\mathcal{O}}\right].\label{eq:L4H}
\end{equation}
Equation~\eqref{eq:L4H} leads to a contact interaction (CI). Its leading term is a low-energy constant, which we regularize with a cutoff $\Lambda_C$,
\begin{equation}
 V_C^{DD}(p, p') = C_0^{DD}\exp\!\left[-\frac{p^4 + p'^4}{\Lambda_C^4}\right],\label{eq:VCDD}
\end{equation}
with $\Lambda_C = 500~\mathrm{MeV}$. This exponential regulator suppresses high-momentum components in the Lippmann-Schwinger equation and follows the prescription used in chiral effective-field-theory studies of the hyperon-nucleon interaction~\cite{Polinder:2006zh,Haidenbauer:2013oca} and subsequently in studies of the $\Lambda_c N$ interaction and its femtoscopic correlations~\cite{HaidenbauerKrein2018,HaidenbauerKreinPeixoto2020}. In the present work the contact strengths are matched to the quark-model kernel and held fixed when the cutoff is varied. We therefore interpret the residual cutoff dependence as a measure of the sensitivity to the regularization prescription, rather than implementing a renormalization procedure aimed at cutoff-independent amplitudes. We use the same regulator form for the three pairs studied here, with constants $C_0^{DD}$, $C_0^{KK}$, and $C_0^{D^*D^*}$.

A single pion cannot be exchanged between two $D^0$ mesons, so the pion contribution starts with two-pion exchange (TPE), which follows from Eq.~\eqref{eq:LHphi}. We include only the diagram with two-pion vertices, and not the diagrams with intermediate $D^*$ mesons.
The TPE potential is
\begin{align}
 V_{2\pi}(q) ={}& \frac{1}{8\pi^3 f^4}\bigg[-\frac{24m_\pi^2 + 5q^2}{2304} + \frac{6m_\pi^2 + q^2}{384}\ln\frac{m_\pi}{4\pi f}\nonumber\\
 & + \frac{(4m_\pi^2 + q^2)^{3/2}}{384\,q}\,\mathrm{artanh}\frac{q}{\sqrt{4m_\pi^2 + q^2}}\bigg],\label{eq:TPE}
\end{align}
with $q^2 = p^2 + p'^2 - 2pp'z$, $m_\pi = 139~\mathrm{MeV}$, and $f = 92.4~\mathrm{MeV}$. Its $S$-wave projection is $\int_{-1}^{1}dz\,V_{2\pi}(q)$, and it is multiplied by the same regulator as the CI.

The wave function $\psi_0(k, r)$ and the phase shift $\delta_0(k)$ are obtained from the Lippmann-Schwinger equation, which is given for the general coupled-channel case in Sec.~\ref{sec:lseq}. For two pseudoscalar mesons, only the $S$-wave element is needed, and the reduced mass is $\mu = m_{D^0}/2$ with $m_{D^0} = 1864.84~\mathrm{MeV}$~\cite{PDG2026}.

\begin{figure}[b]
 \includegraphics[width=0.9\columnwidth]{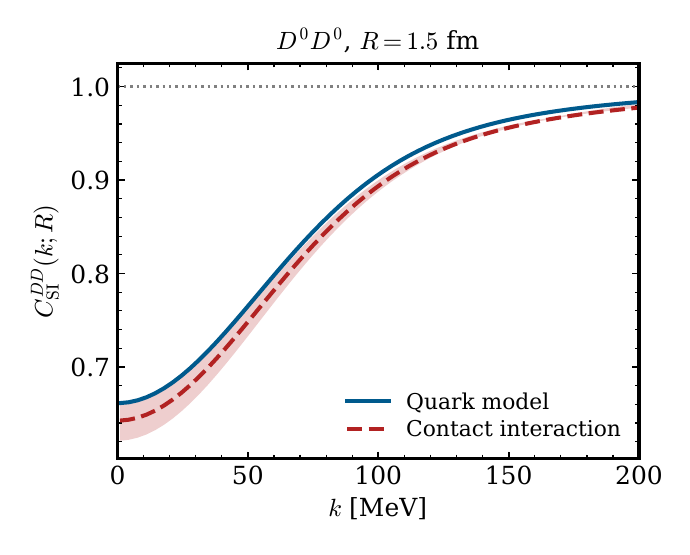}
 \caption{Strong-interaction contribution to the $D^0D^0$ (or $\bar{D}^0\bar{D}^0$) correlation function at $R = 1.5~\mathrm{fm}$ for the quark-model potential of Refs.~\cite{Silverio2022,SilverioThesis2021} (blue solid curve) and for the contact interaction of Eq.~\eqref{eq:C1} (red dashed curve). The band shows the change of the contact result for $\Lambda_C = 400$-$600~\mathrm{MeV}$.}
 \label{fig:ddqm}
\end{figure}

\subsection{\texorpdfstring{Results for $D^0D^0$}{Results for D0D0}}
\label{sec:ddresults}

We determine the constant $C_0^{DD}$ from the quark-model potential of Refs.~\cite{Silverio2022,SilverioThesis2021}. For identical mesons, the symmetrized Born amplitude is twice the pair potential, $T = 2V$~\cite{SzpigelThesis1995}, and it is the pair potential $V$ that enters the Lippmann-Schwinger equation. Its value at zero momentum gives
\begin{align}
C_0^{DD} &= \alpha_s\left[\frac{16}{27\sqrt{3}\,m_q m_Q} + \frac{1}{9}\left(\frac{1}{m_q^2} + \frac{1}{m_Q^2}\right)\right]\nonumber\\[0.25true cm]
 &= 1.01~\mathrm{GeV}^{-2} = 0.0393~\mathrm{fm}^2,\label{eq:C1}
\end{align}
with $\alpha_s = 0.6$, $m_q = 330~\mathrm{MeV}$, and $m_Q = m_c = 1670~\mathrm{MeV}$. These are existing constituent-quark model parameters, as used in Ref.~\cite{SilverioThesis2021}; the same coupling and light-quark mass were employed in earlier studies of light-meson scattering~\cite{BarnesSwanson1992,BarnesSwansonWeinstein1992}. No parameters have been introduced or readjusted to determine $C_0^{DD}$. The contact strength is independent of the meson size parameter $b$, since all normalized Gaussian overlap factors tend to unity at zero external momentum (see the Appendix). The regulator cutoff $\Lambda_C$ is a separate parameter of the hadronic description.

The contribution proportional to $1/m_q^2$ in Eq.~\eqref{eq:C1}, which arises from the hyperfine interaction between the light constituents, accounts for about $61\%$ of $C_0^{DD}$. The mixed light-heavy term accounts for $37\%$, and the heavy-heavy term for only $2\%$. At fixed $\alpha_s$ and $m_q$, the latter two contributions vanish in the limit $m_Q\to\infty$, whereas the contact strength retains the finite repulsive value $\alpha_s/(9m_q^2) \simeq 0.61~\mathrm{GeV}^{-2}$. Thus, even in the heavy-quark limit of the model, the color-magnetic interaction between the light constituents generates a nonvanishing short-range interaction.

Figure~\ref{fig:ddqm} compares the contact interaction for $\Lambda_C = 500~\mathrm{MeV}$ with the full momentum-dependent quark-model potential, given in the Appendix, at $R = 1.5~\mathrm{fm}$. The two curves are close, with scattering lengths of $0.255$ and $0.244~\mathrm{fm}$, respectively, without any fit.

\begin{widetext} 
Figures~\ref{fig:ddci}, \ref{fig:ddtpe}, and~\ref{fig:ddsum} show the strong-interaction contribution and the total correlation function for the CI, the TPE potential, and their sum at $R = 1.0$, $1.5$, and $2.0~\mathrm{fm}$. The contact interaction is repulsive and lowers the correlation function, while TPE alone is weakly attractive and raises it. The sum of both is dominated by the contact repulsion. In all cases, the effect of the strong interaction is larger for smaller $R$, because the particles are more likely to be emitted close to each other, where the short-range part of the potential dominates. At $k = 0$, the sum of CI and TPE gives $C_{\mathrm{SI}}^{DD} = 0.504$, $0.655$, and $0.737$ for $R = 1.0$, $1.5$, and $2.0~\mathrm{fm}$.
The bands show the change when $\Lambda_C$ varies between $400$ and $600~\mathrm{MeV}$. At $k = 0$ the change is less than $0.03$ for all radii, and the repulsive effect is clear for all cutoffs. The bands include only the cutoff dependence, and not the uncertainty of the quark-model parameters.

\begin{figure}[htb]
\includegraphics[width=0.85\textwidth]{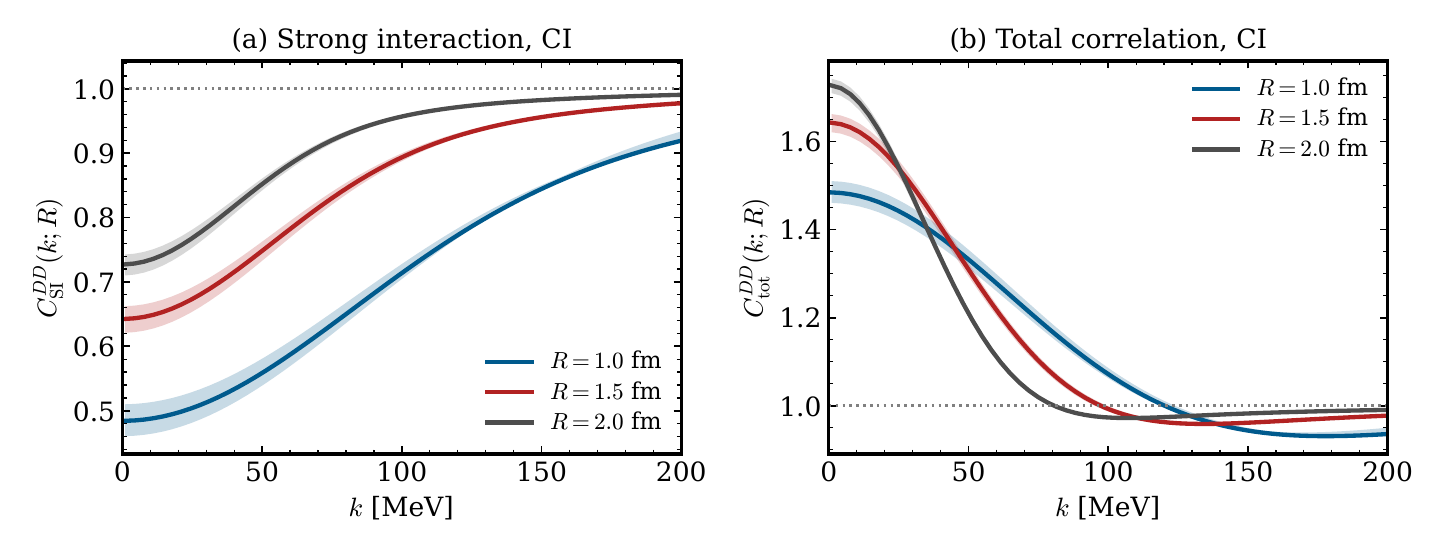}
\caption{$D^0D^0$ correlation function for the contact interaction only: (a) strong-interaction contribution $C_{\mathrm{SI}}^{DD}$ and (b) total for $R = 1.0~\mathrm{fm}$ (blue), $1.5~\mathrm{fm}$ (red), and $2.0~\mathrm{fm}$ (gray). The curves correspond to $\Lambda_C = 500~\mathrm{MeV}$, and the bands show the change for $\Lambda_C = 400$-$600~\mathrm{MeV}$. Without interaction, $C_{\mathrm{SI}}^{DD} = 1$.}
\label{fig:ddci}
\end{figure}

\begin{figure}[htb]
 \includegraphics[width=0.85\textwidth]{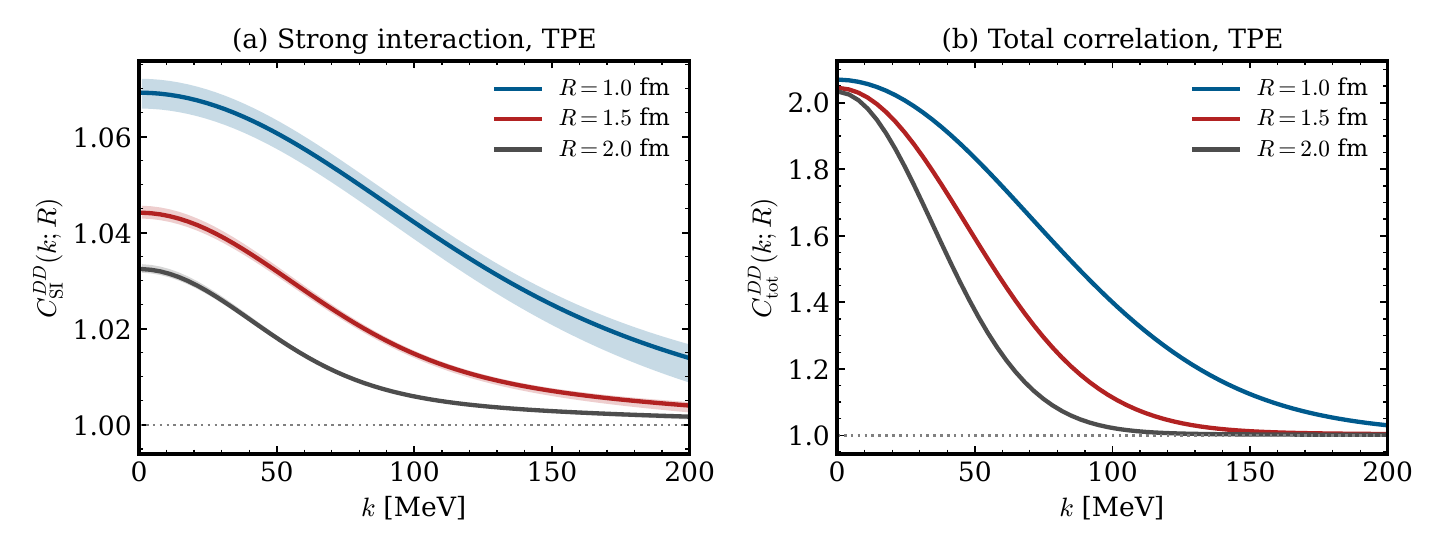}
 \caption{Same as Fig.~\ref{fig:ddci}, but for the two-pion-exchange potential only.}
 \label{fig:ddtpe}
\end{figure}

\begin{figure}[htb]
 \includegraphics[width=0.85\textwidth]{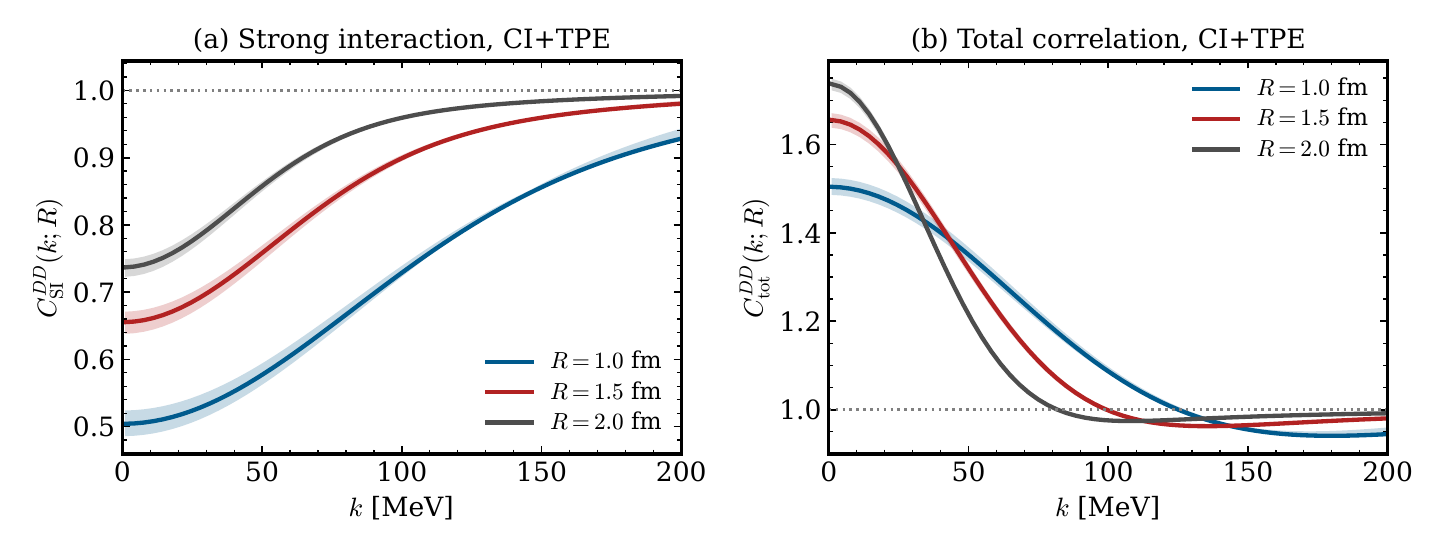}
 \caption{Same as Fig.~\ref{fig:ddci}, but for the sum of the contact interaction and the two-pion-exchange potential.}
 \label{fig:ddsum}
\end{figure}

\end{widetext} 
We fit the phase shift $\delta_0$ with the effective-range expansion of Eq.~\eqref{eq:DDERE}. The CI alone gives $a_0 = 0.255~\mathrm{fm}$ and $r_0 = 0.732~\mathrm{fm}$, TPE alone gives a small negative value, $a_0 = -0.028~\mathrm{fm}$, and the sum of CI and TPE gives $a_0 = 0.246~\mathrm{fm}$ and $r_0 = 0.489~\mathrm{fm}$. The positive scattering length corresponds to repulsion in our sign convention. For $\Lambda_C = 400$-$600~\mathrm{MeV}$, the sum of CI and TPE gives $a_0$ between $0.260$ and $0.234~\mathrm{fm}$ and $r_0$ between $0.680$ and $0.358~\mathrm{fm}$.
The attraction of the TPE potential comes from its short-range terms, which depend on the renormalization scale, taken as $4\pi f$ in Eq.~\eqref{eq:TPE}. When this scale is varied between $500$ and $1500~\mathrm{MeV}$, the scattering length of the sum changes only from $0.249$ to $0.245~\mathrm{fm}$.

The scattering length of the full CI+TPE interaction agrees with the value used in the recent study of $DD$ correlation functions by Yuan and Liu~\cite{YuanLiu2026}. They use a one-boson-exchange potential and a contact interaction, both with the parameters fixed by the lattice QCD scattering length of Ref.~\cite{ShiDD2026}. These references define $k\cot\delta_0 = 1/a_0 + r_0k^2/2$, so a repulsive interaction has a negative scattering length there. With the definition of Eq.~\eqref{eq:DDERE}, which we use for all pairs, the lattice value at the physical pion mass is $a_0 = 0.25(8)(12)~\mathrm{fm}$. Our value is not fitted to this result, because the contact constant comes from the quark model. The effective range has the same sign in both definitions and is less well known. The values in Ref.~\cite{YuanLiu2026} are $-3.1^{+1.4}_{-4.9}~\mathrm{fm}$ for the one-boson-exchange potential and $-2.5^{+1.5}_{-5.5}~\mathrm{fm}$ for the contact interaction, and the lattice value is $-5.7(45)(17)~\mathrm{fm}$, while our value is positive. The correlation functions are therefore expected to be similar near threshold for the same source and can differ as $k$ increases.

\section{\texorpdfstring{$K^0K^0$ Correlation Function}{K0K0 Correlation Function}}
\label{sec:kk}

The $K^0$ ($d\bar{s}$) has the same structure as the $D^0$ ($c\bar{u}$), with one light quark and one heavier quark, but the strange quark is much lighter than the charm quark. Comparing the two pairs therefore shows how the interaction changes with the heavier quark mass. The quark-model potential of Refs.~\cite{Silverio2022,SilverioThesis2021} depends on the flavor only through the quark masses and the meson size, so we use it for $K^0K^0$ with the charm quark replaced by the strange quark. The strange quark is not heavy enough for the HQET expansion of Sec.~\ref{sec:hqet}, so we take the contact interaction directly from the quark model, and we do not include the TPE potential of Eq.~\eqref{eq:TPE}, which was derived for heavy mesons.

\begin{figure}[t]
 \includegraphics[width=0.9\columnwidth]{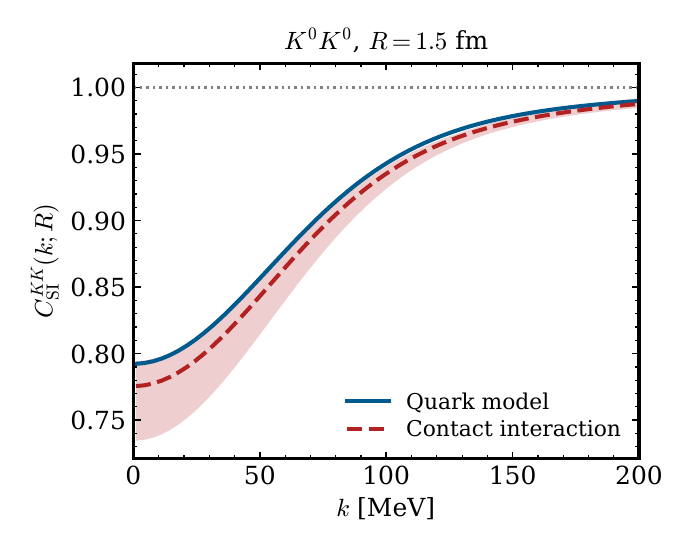}
 \caption{Strong-interaction contribution to the $K^0K^0$ correlation function at $R = 1.5~\mathrm{fm}$ for the quark-model potential (blue solid curve) and for the contact interaction of Eq.~\eqref{eq:CKK} (red dashed curve). The band is explained in Fig.~\ref{fig:kkci}.}
 \label{fig:kkqm}
\end{figure}

The contact constant $C_0^{KK}$ is given by Eq.~\eqref{eq:C1}, with the values of $\alpha_s$ and $m_q$ unchanged from the $D^0D^0$ calculation, and the strange-quark is taken~$m_Q = m_s = 550$~MeV~\cite{BarnesSwansonWeinstein1992,SzpigelThesis1995}. Together, they fix the value of $C_0^{KK}$ without any additional quark-model parameters or fits in the kaon-kaon channel, leading to:   
%
%
\begin{equation}
 C_0^{KK} =  1.96~\mathrm{GeV}^{-2} = 0.0765~\mathrm{fm}^2.\label{eq:CKK}
\end{equation}
For the kaon-meson mass, we use $m_{K^0} = 497.61~\mathrm{MeV}$~\cite{PDG2026} and retain the same range of values of the hadronic regulator cutoff $\Lambda_C$ for $D^0D^0$. Two identical $K^0$ mesons also have spin zero, so Eqs.~\eqref{eq:DDQS} and~\eqref{eq:DDSI} give the quantum-statistical and strong-interaction parts, $C_{\mathrm{QS}}^{KK}$ and $C_{\mathrm{SI}}^{KK}$.

\begin{figure*}
 \includegraphics[width=0.85\textwidth]{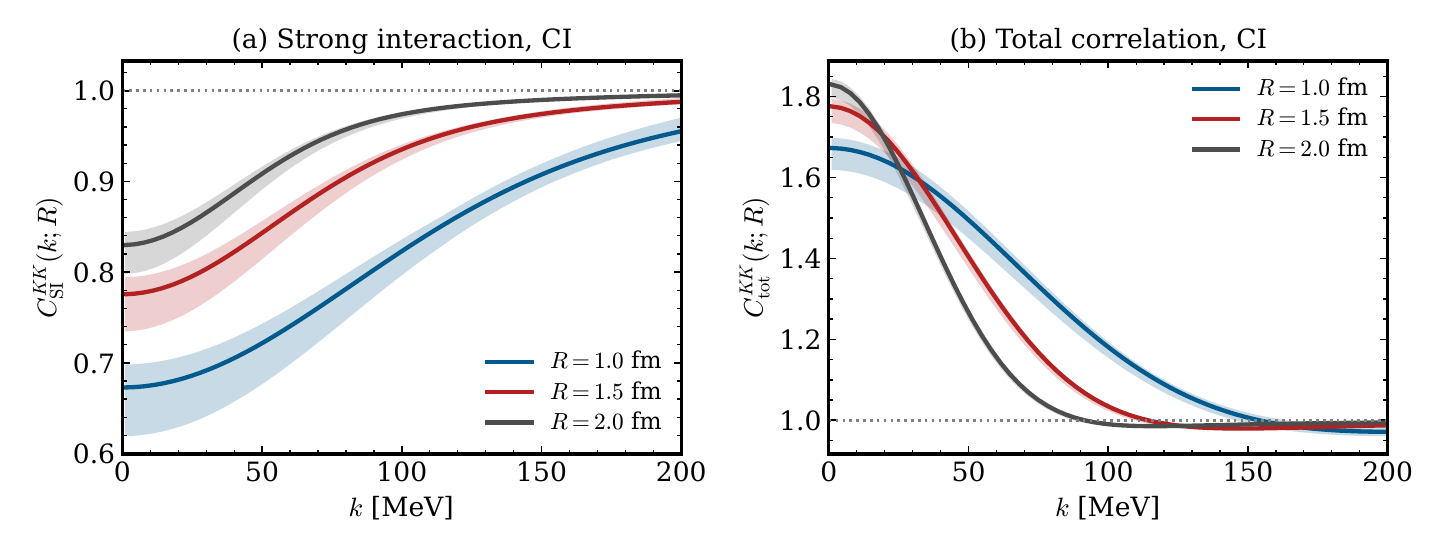}
 \caption{$K^0K^0$ correlation function for the contact interaction: (a) strong-interaction contribution $C_{\mathrm{SI}}^{KK}$ and (b) total $C_{\mathrm{QS}}^{KK} + C_{\mathrm{SI}}^{KK} - 1$ for $R = 1.0~\mathrm{fm}$ (blue), $1.5~\mathrm{fm}$ (red), and $2.0~\mathrm{fm}$ (gray). The curves correspond to $\Lambda_C = 500~\mathrm{MeV}$ and $m_s = 550~\mathrm{MeV}$, and the bands show the change for $\Lambda_C = 400$-$600~\mathrm{MeV}$ and $m_s = 450$-$600~\mathrm{MeV}$. Without interaction, $C_{\mathrm{SI}}^{KK} = 1$.}
 \label{fig:kkci}
\end{figure*}

With the contact strength thus fixed, we first compare the contact interaction with the full momentum-dependent quark-model potential in Fig.~\ref{fig:kkqm} at $R = 1.5~\mathrm{fm}$. As for $D^0D^0$, the two curves are close. The contact interaction gives $a_0 = 0.156~\mathrm{fm}$ and $r_0 = 0.732~\mathrm{fm}$, and the full potential gives $a_0 = 0.145~\mathrm{fm}$. The interaction is repulsive. When $m_s$ changes from $450$ to $600~\mathrm{MeV}$, $a_0$ decreases from $0.178$ to $0.147~\mathrm{fm}$, and when $\Lambda_C$ changes from $400$ to $600~\mathrm{MeV}$, it decreases from $0.162$ to $0.150~\mathrm{fm}$.
When both vary together, $a_0$ stays between $0.142$ and $0.186~\mathrm{fm}$, and this range gives the bands in Figs.~\ref{fig:kkqm} and~\ref{fig:kkci}. They are wider than for $D^0D^0$, because they also include the uncertainty of $m_s$.

Figure~\ref{fig:kkci} shows the strong-interaction contribution and the total correlation function. The repulsion lowers the correlation function, and the effect is larger for smaller $R$. At $k = 0$, we obtain $C_{\mathrm{SI}}^{KK} = 0.673$, $0.776$, and $0.830$ for $R = 1.0$, $1.5$, and $2.0~\mathrm{fm}$.

\begin{figure*}
\includegraphics[width=0.95\textwidth]{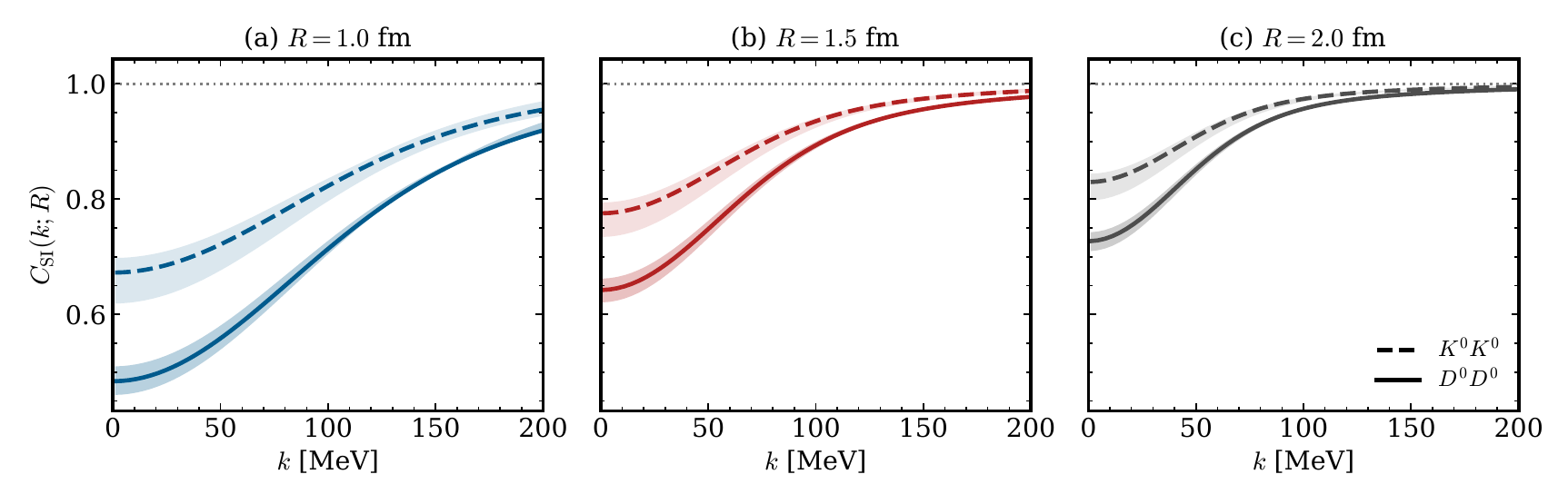}
 \caption{Strong-interaction contribution for $K^0K^0$ (dashed curves, lighter bands) and $D^0D^0$ (solid curves, darker bands) with the contact interaction only, for (a) $R = 1.0~\mathrm{fm}$, (b) $R = 1.5~\mathrm{fm}$, and (c) $R = 2.0~\mathrm{fm}$. The bands are the same as in Figs.~\ref{fig:ddci} and~\ref{fig:kkci}.}
 \label{fig:kkdd}
\end{figure*}

Figure~\ref{fig:kkdd} compares $K^0K^0$ and $D^0D^0$ for the contact interaction. Two effects compete when the charm quark is replaced by the strange quark. The contact constant increases from $1.01$ to $1.96~\mathrm{GeV}^{-2}$, because the quark hyperfine interaction is stronger for smaller quark masses. The light-light contribution remains unchanged, but the mixed term proportional to $1/(m_qm_s)$ now accounts for about $58\%$ of $C_0^{KK}$, compared with $31\%$ from the light-light term and $11\%$ from the strange-strange term. The enhancement is therefore predominantly due to the increased interaction between the light and strange constituents. At the same time, the reduced mass of the pair decreases by a factor of $3.7$, and a lighter pair is less affected by the same potential. In the Born approximation, the scattering length is proportional to the product of the constant and the reduced mass, so the second effect is larger. The scattering length is $0.156~\mathrm{fm}$ for $K^0K^0$ and $0.255~\mathrm{fm}$ for $D^0D^0$, and the correlation function is closer to the free one for kaons at all radii. At low momentum, this difference is larger than the bands.

The calculation uses nonrelativistic kinematics, as for $D^0D^0$, and is therefore most suitable at low relative momentum, where the effect of the strong interaction on the correlation function is largest. The $K^0K^0$ pair has strangeness two, so this channel has no quark-antiquark resonances and gives direct access to the short-range interaction. In experiments, neutral kaons are detected as $K^0_S$ mesons, and the measured $K^0_SK^0_S$ correlation functions~\cite{ALICEKsKs2012} contain $K^0K^0$ and $\bar{K}^0\bar{K}^0$ pairs together with the $K^0\bar{K}^0$ component, where the $f_0(980)$ and $a_0(980)$ resonances contribute. Our results describe the $K^0K^0$ and $\bar{K}^0\bar{K}^0$ part, and a comparison with the data also requires the $K^0\bar{K}^0$ interaction.

\section{\texorpdfstring{$\ds$ Interaction in the $I = 1$, $J^P = 0^+$ Channel}{D*0D*0 Interaction in the I = 1, JP = 0+ Channel}}
\label{sec:model}

The neutral charm vector meson $D^{*0}$ ($c\bar{u}$) carries spin $s_i = 1$, intrinsic parity $P_i = -1$, and isospin $(I_i, I_{3,i}) = (1/2, -1/2)$. Two $D^{*0}$ mesons therefore form an isospin-triplet state with $I = 1$, $I_3 = -1$, and isospin matrix element $\langle\bm{\tau}_1 \cdot \bm{\tau}_2\rangle = +1$. Bose-Einstein symmetry of the identical vector pair requires $(-1)^{L+S} = +1$ for relative orbital angular momentum $L$ and total spin $S \in \{0, 1, 2\}$, while $J^P = 0^+$ restricts $L$ to even values with $L = S$. Only two partial waves enter this channel: ${}^1S_0$ with $(S, L) = (0, 0)$ and ${}^5D_0$ with $(S, L) = (2, 2)$. We order this basis as $\{{}^1S_0, {}^5D_0\}$, with row and column indices labeling outgoing and incoming waves.

In this partial-wave basis, we first construct the short-range interaction. In the quark-interchange model, the overlap of the quark wave functions generates repulsion between two $D^{*0}$ mesons. Following the quark-model matching used in $D^0D^0$ femtoscopy~\cite{Silverio2022,SilverioThesis2021}, we extract the leading contact constant from the spin-singlet quark-interchange kernel~\cite{BarnesSwanson1992,Hadjimichef1998} in the Appendix. Expanding $V_q^{D^*D^*}$ at small momenta $p, p' = \mathcal{O}(Q)$ and taking the $S$-wave average gives
\begin{align}
 2\pi^2\langle V_q^{D^*D^*}\rangle_S &= C_0^{D^*D^*} + \mathcal{O}(Q^2),\nonumber\\
 \langle F\rangle_S &= \frac{1}{2}\int_{-1}^{1} dz\,F,
\end{align}
where $z = \hat{\bm{p}} \cdot \hat{\bm{p}}'$ is the cosine of the scattering angle. Using exactly the same constituent-quark parameters $\alpha_s = 0.6$, $m_q = 330~\mathrm{MeV}$, and $m_Q = 1670~\mathrm{MeV}$ as for $D^0D^0$, the contact constant takes the value
\begin{align}
 C_0^{D^*D^*} &= \alpha_s\left[\frac{16}{81\sqrt{3}\,m_q m_Q}
       +\frac{5}{27}\left(\frac{1}{m_q^2}+\frac{1}{m_Q^2}\right)\right]\nonumber\\
 &= 1.18~\mathrm{GeV}^{-2}
 = 0.0461~\mathrm{fm}^{2}.
\label{eq:C0}
\end{align}

The change relative to $C_0^{DD}$ originates from the different spin matrix elements of the same microscopic interaction, without introducing any new quark-model parameter. In this spin-singlet vector channel, the light-light hyperfine term provides about $86\%$ of the contact strength, the mixed term about $10\%$, and the heavy-heavy term about $3\%$. The dominance of the light constituents is consequently more pronounced than for the pseudoscalar pair. At fixed $\alpha_s$ and $m_q$, the heavy-quark limit of $C_0^{D^*D^*}$ is $5\alpha_s/(27m_q^2) \simeq 1.02~\mathrm{GeV}^{-2}$, giving a ratio $C_0^{D^*D^*}/C_0^{DD}\to 5/3$. This ratio follows from the spin matrix elements of the particular quark-interchange interaction used here, rather than from heavy-quark spin symmetry alone. The vector contact strength at the charm mass is already closer to its limiting value than the pseudoscalar strength. These limits concern the contact constants and do not by themselves determine the heavy-mass behavior of scattering observables, which also depends on the reduced mass.

As for $D^0D^0$, this is the constant of the pair potential $V$ and not of the symmetrized Born amplitude $T = 2V$~\cite{SzpigelThesis1995}. At leading order $\mathcal{O}(Q^0)$, this constant operator carries zero orbital angular momentum and enters only the ${}^1S_0 \to {}^1S_0$ block of the potential. High-momentum loop integrals in the Lippmann-Schwinger equation are regularized with the same form factor and cutoff $\Lambda_C = 500~\mathrm{MeV}$ as in Eq.~\eqref{eq:VCDD},
\begin{equation}
 V_C^{D^*D^*}(p, p') = C_0^{D^*D^*}\exp\!\left[-\frac{p^4 + p'^4}{\Lambda_C^4}\right]
 \begin{pmatrix}1 & 0\\ 0 & 0\end{pmatrix},\label{eq:VC}
\end{equation}
which we write as $V_C$ below. 

We supplement the contact potential with one-pion exchange, which provides the longest-range strong interaction in the $\ds$ channel. Heavy-quark spin and chiral symmetries fix the effective $P^*P^*\pi$ Lagrangian~\cite{Wise1992,BurdmanDonoghue1992,Yan1992,Casalbuoni1997,Ohkoda2012} in the form
\begin{equation}
 \mathcal{L}_{\pi P^* P^*} = 2i\frac{g}{f_\pi}
 \epsilon^{\alpha\beta\mu\nu} v_\alpha P^{*\dagger}_{a\beta} P^*_{b\mu}
 \partial_\nu \hat{\pi}_{ab},
 \label{eq:Lpi}
\end{equation}
where $P^*_{a\mu} = (D^{*+}_\mu, D^{*0}_\mu)$ is the charm vector-meson doublet, $v_\alpha = (1, \bm{0})$ is the heavy-meson four-velocity in the static limit, and $\hat{\pi} = \bm{\tau} \cdot \bm{\pi}/\sqrt{2}$ has neutral-pion component $\hat{\pi}_{22} = -\pi^0/\sqrt{2}$. Here we order the doublet as $(D^{*+}, D^{*0})$, so that $\tau_3 = -1$ for $D^{*0}$. In the normalization of Eq.~\eqref{eq:Lpi}, the kinetic term of the heavy field is $2iP^{*\dagger}\partial_0P^*$, up to a sign from the metric, so each field is divided by $\sqrt{2}$ to obtain the usual normalization of the states in the Lippmann-Schwinger equation. Each vertex is then proportional to $g/(2f_\phi)$. From the tree-level $\pi^0$-exchange amplitude at momentum transfer $\bm{q} = \bm{p} - \bm{p}'$ with a monopole form factor at each vertex, the momentum-space OPE potential reads
\begin{equation}
 V_\pi(\bm{q}) = -\left(\frac{g}{2f_\phi}\right)^2
 \frac{(\bm{T}_1 \cdot \bm{q})(\bm{T}_2 \cdot \bm{q})}{\bm{q}^2 + m_\pi^2}
 F_\pi(\bm{q})\,(\bm{\tau}_1 \cdot \bm{\tau}_2),
 \label{eq:OPE3D}
\end{equation}
with $f_\phi = f_\pi/\sqrt{2}$ and the spin-one operator $(T^i)_{\lambda'\lambda} = i\epsilon^{ijk}\varepsilon_j^{(\lambda')\dagger}\varepsilon_k^{(\lambda)}$~\cite{Ohkoda2012}. The spin-momentum operator splits into central and tensor pieces as $(\bm{T}_1 \cdot \bm{q})(\bm{T}_2 \cdot \bm{q}) = \frac{1}{3}q^2[\bm{T}_1 \cdot \bm{T}_2 + S_{12}(\hat{\bm{q}})]$, with $S_{12}(\hat{\bm{q}}) = 3(\bm{T}_1 \cdot \hat{\bm{q}})(\bm{T}_2 \cdot \hat{\bm{q}}) - \bm{T}_1 \cdot \bm{T}_2$. The factor $(g/2f_\phi)^2$ agrees with Ref.~\cite{Yamaguchi2020}, which corrects the normalization used in Ref.~\cite{Ohkoda2012}. Evaluating the partial-wave projection
\begin{multline}
 V_{\pi,ab}(p, p') = \frac{1}{(4\pi)^2}\int d\Omega_{\hat{\bm{p}}}\,d\Omega_{\hat{\bm{p}}'}\\
 \times \mathcal{Y}_{00}^{(\ell_a S_a)\dagger}(\hat{\bm{p}}) V_\pi(\bm{q})
 \mathcal{Y}_{00}^{(\ell_b S_b)}(\hat{\bm{p}}')
\end{multline}
in the $\{{}^1S_0, {}^5D_0\}$ basis with $\langle\bm{\tau}_1 \cdot \bm{\tau}_2\rangle = 1$ yields
\begin{align}
 V_{\pi,ab}(p, p') &= -\frac{g^2}{96\pi f_\phi^2}
 \int_{-1}^{1} dz\,\frac{F_\pi(q)P_{ab}(p, p', z)}{q^2 + m_\pi^2},\label{eq:OPE}\\
 F_\pi(q) &= \left(\frac{\Lambda_\pi^2 - m_\pi^2}{\Lambda_\pi^2 + q^2}\right)^2,
 \quad q^2 = p^2 + p'^2 - 2pp'z,\nonumber
\end{align}
where $a, b \in \{S, D\}$ label the outgoing and incoming partial waves. The angular projection polynomials take the form
\begin{align}
 P_{SS} &= -2q^2,\nonumber\\
 P_{SD} &= -\frac{\sqrt{2}}{2}\big[p^2(3z^2 - 1) - 4pp'z + 2p'^2\big],\nonumber\\
 P_{DS} &= -\frac{\sqrt{2}}{2}\big[2p^2 - 4pp'z + p'^2(3z^2 - 1)\big],\nonumber\\
 P_{DD} &= 2pp'z - \frac{1}{2}(p^2 + p'^2)(3z^2 - 1).\label{eq:angular}
\end{align}
After integration over $z$, time-reversal invariance yields $V_{\pi,SD}(p, p') = V_{\pi,DS}(p', p)$.

Following Ref.~\cite{Ohkoda2012}, we take $g = 0.59$, as determined from the $D^{*+}$ decay width~\cite{CLEO2001}, $f_\pi = 132~\mathrm{MeV}$ ($f_\phi = 93.34~\mathrm{MeV}$), and the monopole cutoff $\Lambda_\pi = 1121~\mathrm{MeV}$ estimated from heavy-meson sizes in the constituent-quark model. The same vertex gives the decay width $\Gamma(D^{*+} \to D^0\pi^+) = g^2p_\pi^3/(6\pi f_\pi^2) = 64.5~\mathrm{keV}$ for a pion momentum $p_\pi = 39.3~\mathrm{MeV}$. We compare this value with the CLEO measurement~\cite{CLEO2001}, where the total width of $96~\mathrm{keV}$ and the branching fraction of $67.7\%$ give $65~\mathrm{keV}$, and the two agree. Note that Eq.~\eqref{eq:OPE} keeps the full momentum-space factor $q^2/(q^2 + m_\pi^2) = 1 - m_\pi^2/(q^2 + m_\pi^2)$ inside the form-factor integral, whereas coordinate-space potentials such as Eq.~(22) of Ref.~\cite{Ohkoda2012} subtract the zero-range $\delta^{(3)}(\bm{r})$ term before applying the regulator. With the full derivative factor, the tree-level OPE potential vanishes at $\bm{q} = \bm{0}$, and the form factor $F_\pi(q)$ spreads its constant term over distances of order $\Lambda_\pi^{-1}$. The contact constant $C_0^{D^*D^*}$ in Eq.~\eqref{eq:C0} comes from one-gluon-exchange quark interchange at $\bm{p} = \bm{p}' = \bm{0}$ and supplies the $\mathcal{O}(Q^0)$ short-range repulsion.
At finite momentum, the smeared constant term of the OPE and $V_C$ both act at short distances and can still overlap. We treat this remaining overlap as part of the cutoff uncertainty discussed in Sec.~\ref{sec:source}.
In Sec.~\ref{sec:results}, we evaluate the contact potential $V_C$, the OPE potential $V_\pi$, and the total potential $V = V_C + V_\pi$ in both the pure ${}^1S_0$ channel and the coupled $\{{}^1S_0, {}^5D_0\}$ channel.

\section{\texorpdfstring{Coupled-Channel Formalism for $\ds$}{Coupled-Channel Formalism for D*0D*0}}
\label{sec:formalism}

\subsection{Lippmann-Schwinger equation and scattering wave functions}
\label{sec:lseq}

For two identical mesons with reduced mass $\mu = m_{D^{*0}}/2$, the real off-shell reaction matrix $\Mmat_{ab}(p, p'; k)$ satisfies the coupled Lippmann-Schwinger equation
\begin{multline}
 \Mmat_{ab}(p, p'; k) = V_{ab}(p, p')\\
 +\frac{4\mu}{\pi}\sum_c\mathcal P\int_0^\infty dq\,
 \frac{q^2 V_{ac}(p, q)\Mmat_{cb}(q, p'; k)}{k^2 - q^2},
 \label{eq:LS}
\end{multline}
where $c \in \{S, D\}$ runs over the coupled partial waves and $\mathcal{P}$ denotes the Cauchy principal value, evaluated in natural units ($\hbar = c = 1$) by the Haftel-Tabakin subtraction method~\cite{Haftel1970}.

From the half-on-shell reaction matrix $\Mmat_{ab}(q, k; k)$, the real radial standing-wave matrix in coordinate space is given by
\begin{multline}
 \Phi_{ab}(k, r) = \delta_{ab}j_{\ell_a}(kr)\\
 +\frac{4\mu}{\pi}\mathcal P\int_0^\infty dq\,
 \frac{q^2 j_{\ell_a}(qr)\Mmat_{ab}(q, k; k)}{k^2 - q^2},
 \label{eq:standing}
\end{multline}
where $j_{\ell_a}$ denotes the spherical Bessel function with $\ell_S = 0$ and $\ell_D = 2$. In terms of the dimensionless on-shell reactance matrix $K$, the normalized scattering wave-function matrix $\Psi(k, r)$ reads
\begin{equation}
 K = -2\mu k\Mmat(k, k; k),\qquad
 \Psi(k, r) = \Phi(k, r)(I - iK)^{-1},\label{eq:normalization}
\end{equation}
where $I$ is the $2 \times 2$ identity matrix. Both radial wave functions remain regular at $r = 0$. Solving Eq.~\eqref{eq:LS} for the full $2 \times 2$ reaction matrix allows the factor $(I - iK)^{-1}$ to mix $\Phi_{aS}$ and $\Phi_{aD}$ coherently before we select the $S$-wave-incident column $\Psi_{aS}(k, r)$. Direct evaluation down to the origin avoids the short-distance divergences of asymptotic Hankel wave functions in higher partial waves~\cite{Murase2025,MuraseRegularized2025}.

Low-energy scattering parameters are extracted from the symmetric on-shell reaction matrix $\Mmat(k, k; k)$. Diagonalizing $\Mmat(k, k; k)$ defines the ${}^1S_0$-dominated eigenphase $\delta_S(k)$, whose low-momentum effective-range expansion takes the standard form
\begin{equation}
 k\cot\delta_S(k) = -\frac{1}{a_0} + \frac{1}{2}r_0 k^2 + \cdots,
 \quad a_0 = 2\mu\Mmat_{SS}(0, 0; 0).\label{eq:ERE}
\end{equation}
With the scattering amplitude $f_0(0) = -a_0$, a positive scattering length $a_0$ corresponds to net repulsion (or a bound state), while a negative value of $a_0$ corresponds to net attraction below the binding threshold.

\subsection{Koonin-Pratt source integral and partial-wave decomposition}
\label{sec:kp}

For the vector pair, we use the same Gaussian source $S(r)$ as in Eq.~\eqref{eq:source}, whose root-mean-square pair separation is $\sqrt{\langle r^2\rangle} = \sqrt{6}R$. Although collective expansion and coalescence models can produce non-Gaussian tails in high-energy collisions~\cite{YuanLiu2026}, the Gaussian source profile is a simple reference for typical radii $R = 1.0$, $1.5$, and $2.0~\mathrm{fm}$. The smallest value lies within the range $0.85$-$1.3~\mathrm{fm}$ that ALICE obtained for a common baryon source in high-multiplicity $pp$ collisions~\cite{ALICESource2020}, while the larger values represent more extended sources.

For an unpolarized pair of identical spin-one mesons, total spin states $S = 0, 1, 2$ enter with statistical weights $w_S = (2S + 1)/9$~\cite{Lednicky2006}. Because spatial exchange is symmetric for $S = 0, 2$ and antisymmetric for $S = 1$, the signed spin sum equals $(1 - 3 + 5)/9 = 1/3$ and leads to the free quantum-statistical correlation function
\begin{equation}
 C_{\mathrm{QS}}(k; R) = 1 + \frac{1}{3}e^{-4k^2R^2}.
 \label{eq:QS}
\end{equation}
At zero relative momentum, $C_{\mathrm{QS}}(0; R)$ equals $4/3$ for any source radius $R$. When the strong potential acts in the $J^P = 0^+$ channel, an incoming ${}^1S_0$ wave scatters into the outgoing radial wave functions $\Psi_{SS}(k, r)$ and $\Psi_{DS}(k, r)$. As a simplifying assumption, we keep all other incident waves free, namely the incident ${}^5D_0$ wave, higher partial waves, and the $S = 1$ and remaining $S = 2$ channels. At low relative momentum, the $\ell = 2$ centrifugal barrier suppresses the incoming ${}^5D_0$ radial wave inside a compact source as $j_2(kr) \simeq (kr)^2/15$ for $kr \ll 1$, whereas an incoming ${}^1S_0$ wave enters with $j_0(0) = 1$ and generates $\Psi_{DS}(k, r)$ at short distances even at $k = 0$.
The correlation shift from the incident ${}^5D_0$ wave vanishes at threshold, so it does not change the threshold results. It stays below $2 \times 10^{-4}$ for $k \le 100~\mathrm{MeV}$ and reaches $5.5 \times 10^{-4}$ at $k = 200~\mathrm{MeV}$ for $R = 1.0~\mathrm{fm}$, which is about $4\%$ of $C_{\mathrm{SI}}(k; R)$ at this momentum. It is larger than the mixing shift $\Delta C(k; R)$ defined below at the highest momenta considered here.
Orthogonality of the spin-angular states removes interference terms after integration over angles. The strong-interaction shift and total correlation function then read
\begin{align}
 C_{\mathrm{SI}}(k; R) ={}& \frac{2}{9}\,4\pi\int_0^\infty dr\,r^2 S(r)
 \big[|\Psi_{SS}(k, r)|^2\nonumber\\
 &\hspace{25mm} + |\Psi_{DS}(k, r)|^2 - j_0^2(kr)\big],\label{eq:SI}\\
 C_{\mathrm{tot}}(k; R) ={}& C_{\mathrm{QS}}(k; R) + C_{\mathrm{SI}}(k; R).
 \label{eq:total}
\end{align}
Since $C_{\mathrm{SI}}(k; R)$ is the change with respect to the free case, it is negative when the interaction lowers the correlation function, while $C_{\mathrm{tot}}(k; R)$ remains positive. Here the factor $2/9$ combines Bose-Einstein symmetrization ($2$) with the spin-singlet multiplicity weight ($w_0 = 1/9$). Subtracting $j_0^2(kr)$ removes the unperturbed $S$-wave piece included in $C_{\mathrm{QS}}(k; R)$.

To analyze tensor coupling, we split $C_{\mathrm{SI}}(k; R)$ into $C_S$ and $C_D \ge 0$ by integrating $|\Psi_{SS}|^2 - j_0^2(kr)$ and $|\Psi_{DS}|^2$ with weight $(8\pi/9)r^2 S(r)$. Subtracting the pure ${}^1S_0$ result from the coupled $\{{}^1S_0, {}^5D_0\}$ result at identical $(k, R)$ defines
\begin{equation}
 \Delta C \equiv C_{\mathrm{tot}}^{SD} - C_{\mathrm{tot}}^{S}
 = \underbrace{C_S^{SD} - C_S^{S}}_{\Delta C_S} + C_D^{SD}.
 \label{eq:decomp}
\end{equation}
The free correlation function $C_{\mathrm{QS}}(k; R)$ cancels in this difference. As a result, $\Delta C_S$ measures the tensor-induced modification of the ${}^1S_0$ wave function, while $C_D^{SD}$ gives the direct contribution from the outgoing ${}^5D_0$ wave function.

\section{\texorpdfstring{Results for $\ds$}{Results for D*0D*0}}
\label{sec:results}

In the numerical calculation, the meson masses are taken from the Particle Data Group (PDG)~\cite{PDG2026} as $m_{D^{*0}} = 2006.86~\mathrm{MeV}$ and $m_{\pi^0} = 134.98~\mathrm{MeV}$, which give the reduced mass $\mu = 1003.43~\mathrm{MeV}$ and the two-meson threshold $2m_{D^{*0}} = 4013.72~\mathrm{MeV}$. Because the decay width of the $D^{*0}$ meson is small, we neglect the $D^{*0}$ width in the two-body propagator. Using the potential parameters introduced in Sec.~\ref{sec:model}, we compute the threshold scattering lengths and momentum correlation functions over $0 \le k \le 200~\mathrm{MeV}$ for Gaussian source radii $R = 1.0$, $1.5$, and $2.0~\mathrm{fm}$.

\subsection{Contact and one-pion-exchange contributions}
\label{sec:potentials}

\begin{figure*}[t]
 \includegraphics[width=\textwidth]{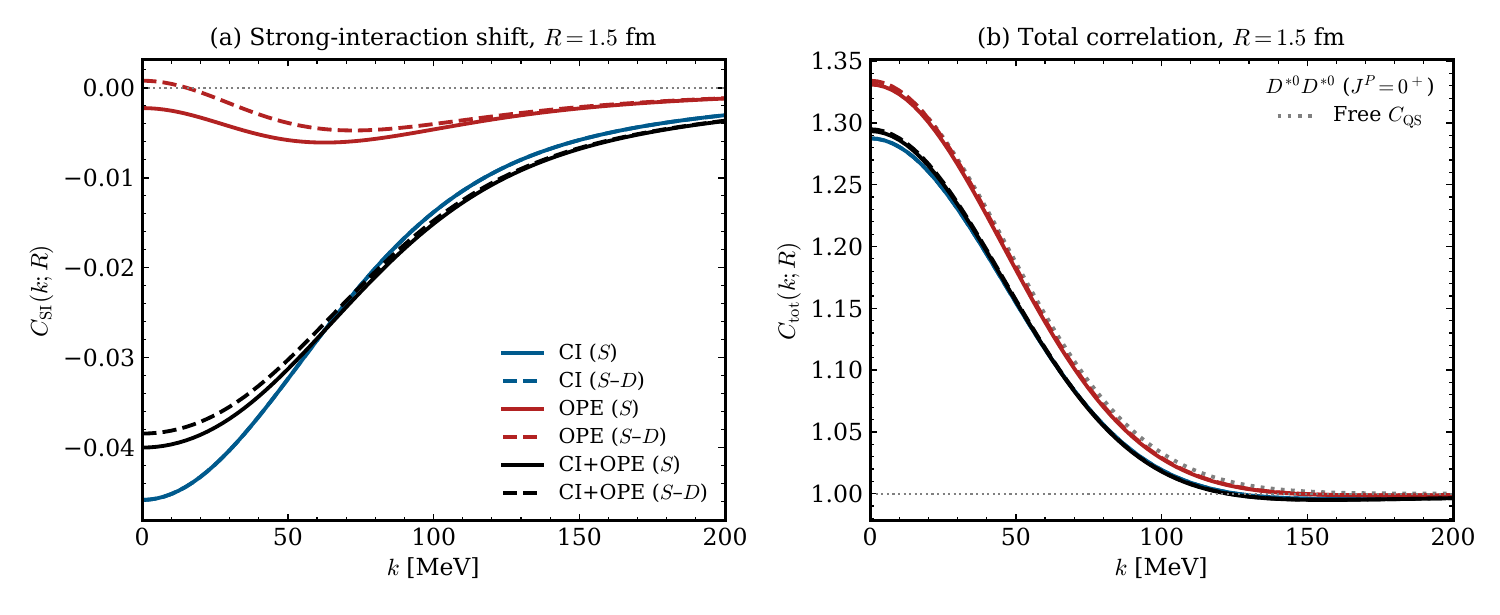}
 \caption{Strong-interaction shift $C_{\mathrm{SI}}(k; R)$ (left) and total correlation function $C_{\mathrm{tot}}(k; R)$ (right) at $R = 1.5~\mathrm{fm}$ for the contact (CI), OPE, and combined CI+OPE potentials. Solid curves show pure ${}^1S_0$ calculations, dashed curves show coupled $\{{}^1S_0, {}^5D_0\}$ calculations, and the dotted gray curve in panel~(b) shows the free correlation function $C_{\mathrm{QS}}(k; R)$. The solid and dashed contact curves coincide because $V_C$ acts only in the ${}^1S_0$ partial wave.}
 \label{fig:potentials}
\end{figure*}

Figure~\ref{fig:potentials} shows the strong-interaction shift $C_{\mathrm{SI}}(k; R)$ and the total correlation function $C_{\mathrm{tot}}(k; R)$ at $R = 1.5~\mathrm{fm}$ for the contact potential $V_C$, the OPE potential $V_\pi$, and their sum $V_C + V_\pi$. The contact potential alone is repulsive. Because $V_C$ acts only in the ${}^1S_0$ partial wave, the pure ${}^1S_0$ curve and the coupled curve coincide. The repulsion lowers $|\Psi_{SS}|^2$ below $j_0^2(kr)$, so that $C_{\mathrm{SI}}(0; 1.5~\mathrm{fm}) = -0.0458$ and $C_{\mathrm{tot}}(0; 1.5~\mathrm{fm}) = 1.288$. The effect of the OPE potential alone is much smaller, with $C_{\mathrm{SI}}(0; 1.5~\mathrm{fm}) = -0.0022$ in the pure ${}^1S_0$ channel and $+0.0008$ in the coupled $\{{}^1S_0, {}^5D_0\}$ channel. When $V_C$ and $V_\pi$ are combined, the contact repulsion dominates, and the coupled correlation function at threshold is $C_{\mathrm{tot}}(0; 1.5~\mathrm{fm}) = 1.295$, below the free value $4/3$.

\begin{table*}[t]
\caption{Threshold scattering lengths $a_0 = 2\mu\Mmat_{SS}(0, 0; 0)$ and total correlation functions $C_{\mathrm{tot}}(0; 1.5~\mathrm{fm})$ in the pure ${}^1S_0$ ($S$) and coupled $\{{}^1S_0, {}^5D_0\}$ ($SD$) channels, where CI denotes the contact interaction.}
\label{tab:threshold}
\begin{ruledtabular}
\begin{tabular}{lrrrr}
Interaction & $a_0^{S}$ [fm] & $a_0^{SD}$ [fm] & $C_{\mathrm{tot}}^{S}(0; 1.5~\mathrm{fm})$ & $C_{\mathrm{tot}}^{SD}(0; 1.5~\mathrm{fm})$\\
\hline
CI & $0.2975$ & $0.2975$ & $1.2875$ & $1.2875$ \\
OPE & $-0.0326$ & $-0.0523$ & $1.3311$ & $1.3341$ \\
CI + OPE & $0.2162$ & $0.2045$ & $1.2933$ & $1.2949$ \\
\end{tabular}
\end{ruledtabular}
\end{table*}

Table~\ref{tab:threshold} lists the threshold scattering lengths $a_0$ and the corresponding values of $C_{\mathrm{tot}}(0; 1.5~\mathrm{fm})$. The repulsive contact potential alone gives $a_0 = 0.298~\mathrm{fm}$, close to the value $0.255~\mathrm{fm}$ found for $D^0D^0$, since the two contact constants are similar. For the pure OPE potential, coupling to the ${}^5D_0$ partial wave increases the magnitude of the attractive scattering length from $-0.033$ to $-0.052~\mathrm{fm}$, because the tensor force gives additional attraction at second order~\cite{Ohkoda2012,Li2013}. When both potentials act together, the OPE attraction reduces the scattering length of the contact interaction to $a_0^S = 0.216~\mathrm{fm}$ in the pure ${}^1S_0$ channel and to $a_0^{SD} = 0.205~\mathrm{fm}$ with tensor $S$-$D$ coupling. The total interaction is therefore repulsive and there is no bound state, in line with the coupled-channel one-boson-exchange study of Ref.~\cite{Li2013}, which does not support a molecular state with $I(J^P) = 1(0^+)$.

The sign of the scattering length alone does not always give the sign of the correlation shift. The pure ${}^1S_0$ OPE potential has a small negative scattering length, but $C_{\mathrm{SI}}^S(0; R)$ is also negative at $R = 1.0$ and $1.5~\mathrm{fm}$. The scattering length controls only the asymptotic wave function at large $r$, while the source weight $r^2 S(r)$ also samples the interior region, where the form factor spreads the zero-range term of the OPE and gives a short-range repulsion. The radial integral must therefore use the complete Lippmann-Schwinger solution~\cite{MuraseRegularized2025,LiuXie2026} and not only the asymptotic wave function~\cite{Lednicky1982}.

\subsection{Source-size dependence and cutoff sensitivity}
\label{sec:source}

\begin{figure*}[t]
 \includegraphics[width=\textwidth]{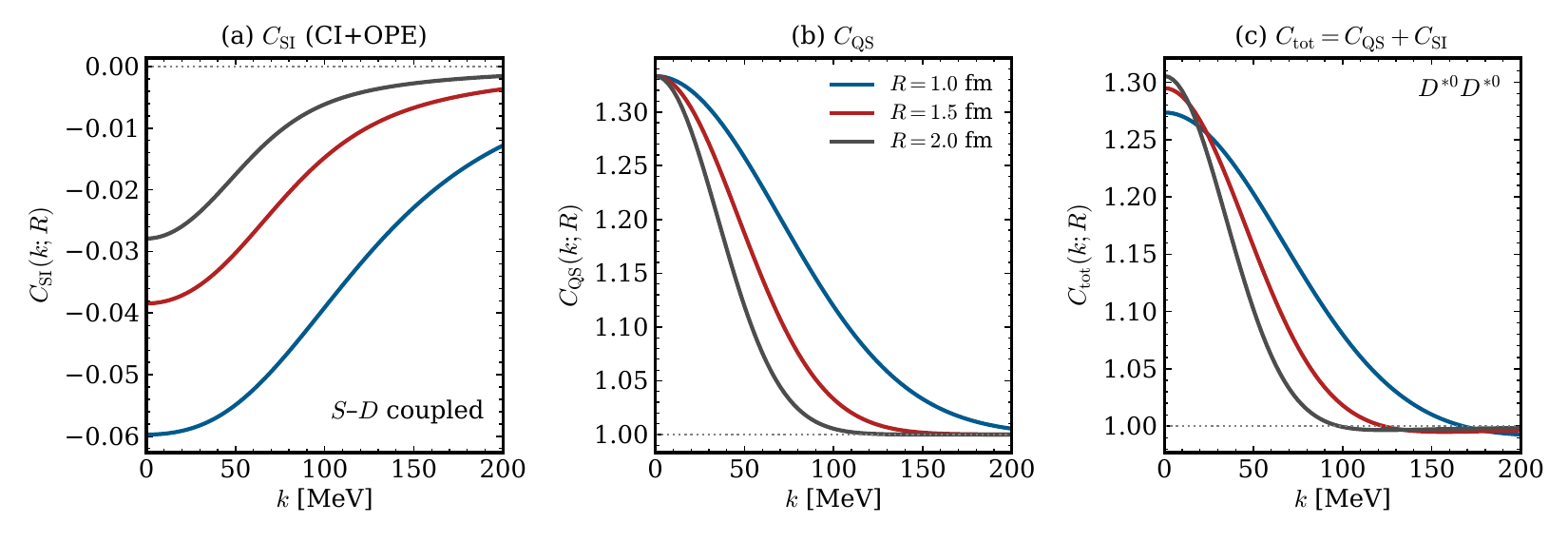}
 \caption{Source-radius dependence of the $\ds$ correlation function in the coupled $\{{}^1S_0, {}^5D_0\}$ channel for the contact-plus-OPE potential: (a) strong-interaction shift $C_{\mathrm{SI}}(k; R)$, (b) free correlation function $C_{\mathrm{QS}}(k; R)$, and (c) total correlation function $C_{\mathrm{tot}}(k; R)$. Blue, red, and gray curves correspond to $R = 1.0$, $1.5$, and $2.0~\mathrm{fm}$, respectively.}
 \label{fig:source}
\end{figure*}

Figure~\ref{fig:source} displays $C_{\mathrm{SI}}(k; R)$, $C_{\mathrm{QS}}(k; R)$, and $C_{\mathrm{tot}}(k; R)$ for coupled $\{{}^1S_0, {}^5D_0\}$ scattering at $R = 1.0$, $1.5$, and $2.0~\mathrm{fm}$. Larger source radii narrow the Bose-Einstein peak in panel~(b) while keeping $C_{\mathrm{QS}}(0; R) = 4/3$. In panel~(a), $C_{\mathrm{SI}}(k; R)$ is negative for all three radii. At $k = 0$ it is $-0.0597$, $-0.0384$, and $-0.0279$ for $R = 1.0$, $1.5$, and $2.0~\mathrm{fm}$, giving $C_{\mathrm{tot}}(0; R) = 1.274$, $1.295$, and $1.305$.

The dependence on the source radius is the same as for $D^0D^0$ and $K^0K^0$. For a smaller source, the pairs are emitted at shorter separations, where the repulsive contact potential keeps $|\Psi_{SS}(0, r)|^2 < 1$, and the shift is larger. For a larger source, most pairs are emitted outside the range of the potential, and the correlation function is closer to the free one. The magnitude of $C_{\mathrm{SI}}(k; R)$ is largest at $k = 0$ and decreases as $k$ increases, faster for larger $R$. Short-distance wave-function sensitivity of the same type also enters combined analyses of femtoscopic correlation functions and production line shapes~\cite{Albaladejo2024}.

\begin{figure}[t]
 \includegraphics[width=\columnwidth]{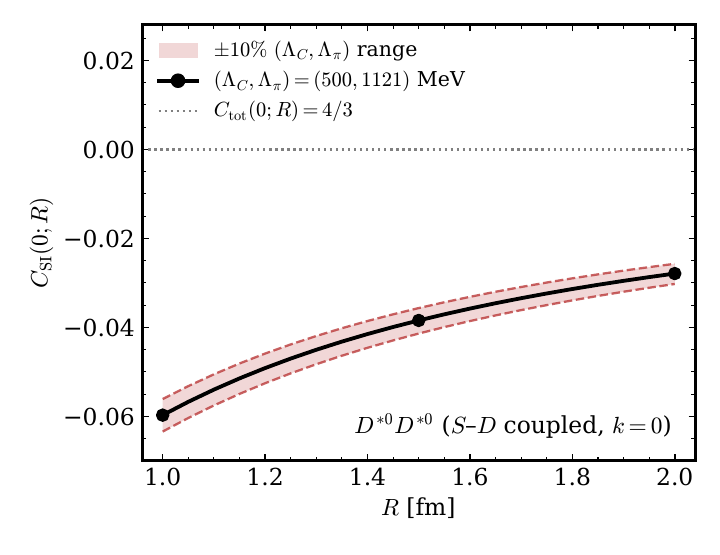}
 \caption{Threshold strong-interaction shift $C_{\mathrm{SI}}(0; R)$ in the coupled $\{{}^1S_0, {}^5D_0\}$ channel across $1.0 \le R \le 2.0~\mathrm{fm}$ for the combined CI+OPE potential. The black curve with solid circles marks the central cutoffs $(\Lambda_C, \Lambda_\pi) = (500, 1121)~\mathrm{MeV}$ at $R = 1.0$, $1.5$, and $2.0~\mathrm{fm}$. The shaded band bounded by dashed curves spans the nine combinations obtained by varying $\Lambda_C$ and $\Lambda_\pi$ independently by $\pm 10\%$, and the horizontal dotted line indicates $C_{\mathrm{SI}}(0; R) = 0$, i.e., $C_{\mathrm{tot}}(0; R) = 4/3$.}
 \label{fig:cutoff}
\end{figure}

Figure~\ref{fig:cutoff} shows the threshold shift when $\Lambda_C \in \{450, 500, 550\}~\mathrm{MeV}$ and $\Lambda_\pi \in \{1008.9, 1121, 1233.1\}~\mathrm{MeV}$ are varied independently by $\pm 10\%$.
In the pure ${}^1S_0$ channel, $a_0^S$ lies between $0.198~\mathrm{fm}$ at $(550, 1233.1)~\mathrm{MeV}$ and $0.236~\mathrm{fm}$ at $(450, 1008.9)~\mathrm{MeV}$. With tensor $S$-$D$ coupling included, $a_0^{SD}$ is positive for all nine cutoff pairs and lies between $0.185$ and $0.226~\mathrm{fm}$. The threshold shift $C_{\mathrm{SI}}(0; R)$ is between $-0.0634$ and $-0.0561$ at $R = 1.0~\mathrm{fm}$, between $-0.0414$ and $-0.0357$ at $R = 1.5~\mathrm{fm}$, and between $-0.0302$ and $-0.0257$ at $R = 2.0~\mathrm{fm}$. For each cutoff pair, $C_{\mathrm{SI}}(0; R)$ increases with $R$ and stays negative, so the repulsive effect does not depend on the choice of the cutoffs in this range.

\subsection{\texorpdfstring{Effect of tensor-induced $S$-$D$ mixing}{Effect of tensor-induced S-D mixing}}
\label{sec:mixing}

\begin{figure*}[t]
 \includegraphics[width=\textwidth]{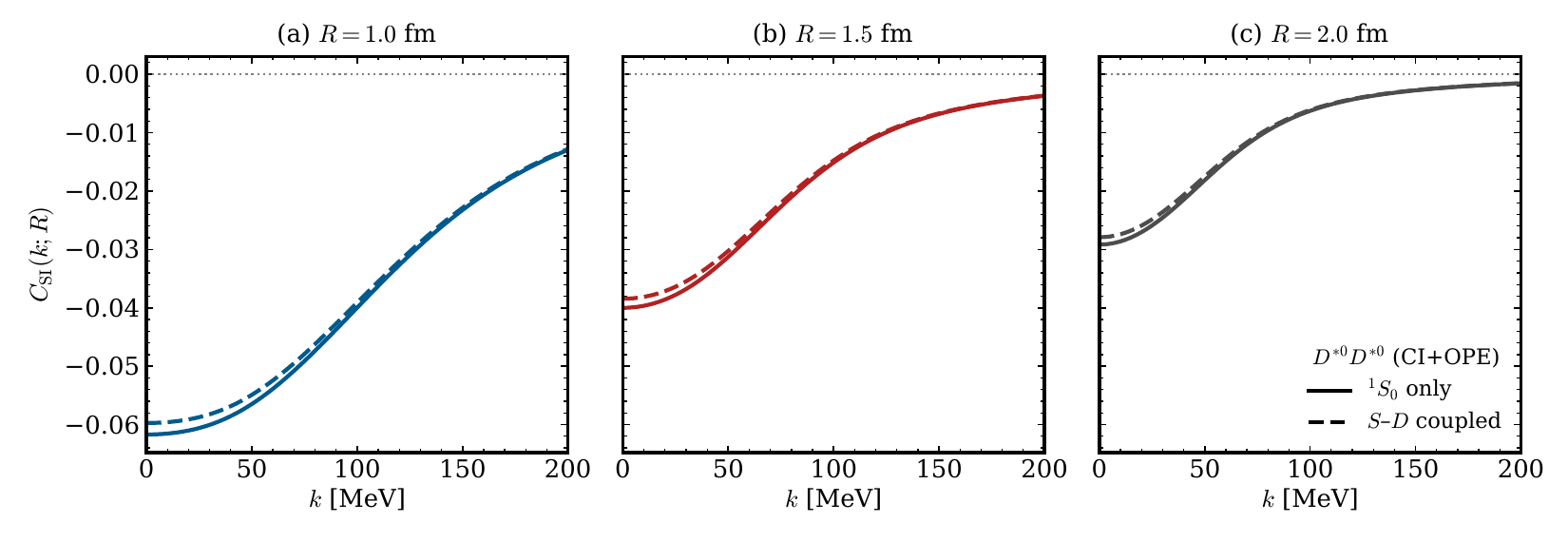}
 \caption{Strong-interaction shift $C_{\mathrm{SI}}(k; R)$ of $\ds$ with the full contact and OPE interaction in the pure ${}^1S_0$ channel (solid curves) compared with the coupled $\{{}^1S_0, {}^5D_0\}$ channel (dashed curves) at (a) $R = 1.0~\mathrm{fm}$, (b) $R = 1.5~\mathrm{fm}$, and (c) $R = 2.0~\mathrm{fm}$.}
 \label{fig:mixing}
\end{figure*}

Figure~\ref{fig:mixing} compares the strong-interaction shift $C_{\mathrm{SI}}(k; R)$ obtained from the pure ${}^1S_0$ channel and from the coupled $\{{}^1S_0, {}^5D_0\}$ channel for the full potential at $R = 1.0$, $1.5$, and $2.0~\mathrm{fm}$. Without coupling to the ${}^5D_0$ wave, $C_{\mathrm{SI}}^S(0; R)$ is $-0.0617$, $-0.0400$, and $-0.0292$ for $R = 1.0$, $1.5$, and $2.0~\mathrm{fm}$. Tensor $S$-$D$ coupling increases $C_{\mathrm{SI}}(k; R)$ at all relative momenta, but the change is small. At $k = 0$, the shifts are $\Delta C(0; R) = +0.0020$, $+0.0016$, and $+0.0013$, which reduce the suppression by $3\%$-$4\%$.

\begin{figure*}[t]
 \includegraphics[width=\textwidth]{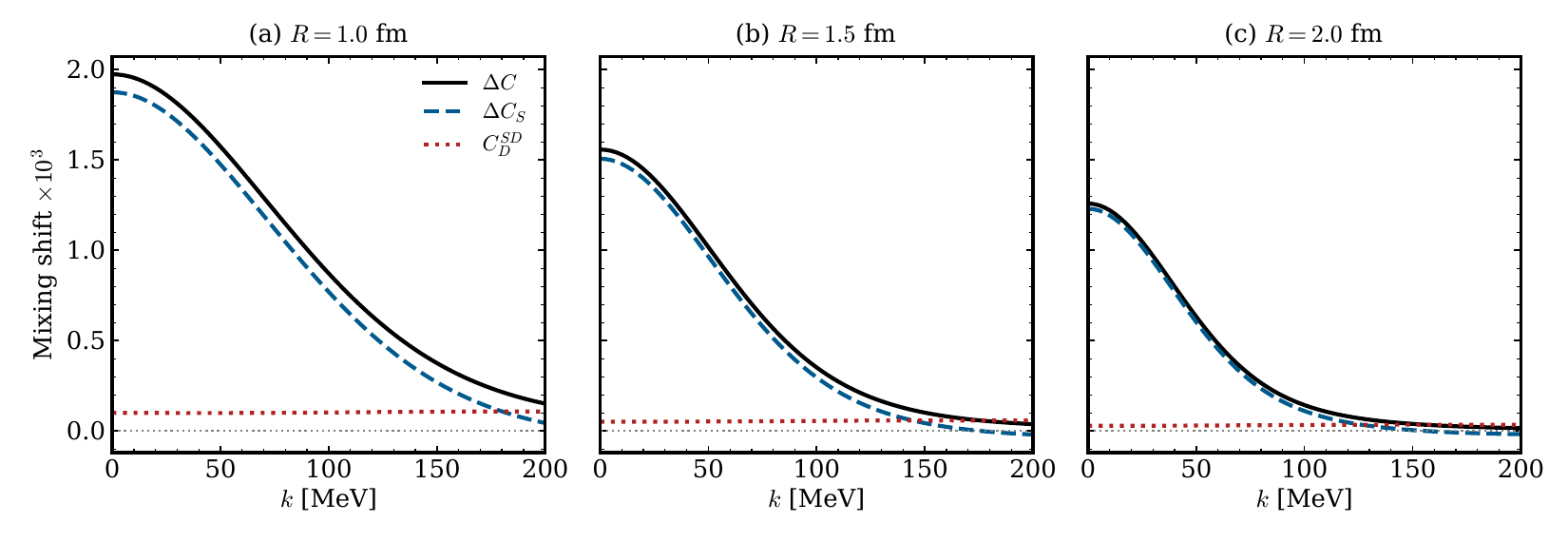}
 \caption{Partial-wave decomposition of the $S$-$D$ mixing shift $\Delta C(k; R)$ (black solid curves) for the combined CI+OPE potential at $R = 1.0$, $1.5$, and $2.0~\mathrm{fm}$ into the ${}^1S_0$ modification $\Delta C_S(k; R)$ (blue dashed curves) and the outgoing ${}^5D_0$ contribution $C_D^{SD}(k; R)$ (red dotted curves) defined in Eq.~\eqref{eq:decomp}. The values are multiplied by $10^3$.}
 \label{fig:decomposition}
\end{figure*}

Figure~\ref{fig:decomposition} shows the partial-wave decomposition of $\Delta C(k; R)$ into $\Delta C_S(k; R)$ and $C_D^{SD}(k; R)$ according to Eq.~\eqref{eq:decomp}. Near threshold, the modified ${}^1S_0$ wave function dominates the mixing shift. At $k = 0$, $C_D^{SD}(0; R)$ equals $1.0 \times 10^{-4}$, $0.5 \times 10^{-4}$, and $0.3 \times 10^{-4}$ for $R = 1.0$, $1.5$, and $2.0~\mathrm{fm}$, which correspond to $5.0\%$, $3.3\%$, and $2.3\%$ of $\Delta C(0; R)$. The rest comes from $\Delta C_S(0; R)$, because second-order ${}^1S_0 \to {}^5D_0 \to {}^1S_0$ tensor transitions generate attraction in the ${}^1S_0$ channel, while the centrifugal barrier suppresses $|\Psi_{DS}|^2$ at large distances. The total mixing shift $\Delta C(k; R)$ decreases with $k$ and stays positive up to $200~\mathrm{MeV}$.
Above $k \approx 150$, $120$, and $100~\mathrm{MeV}$ for $R = 1.0$, $1.5$, and $2.0~\mathrm{fm}$, however, $\Delta C(k; R)$ is smaller than the neglected incident ${}^5D_0$ contribution discussed in Sec.~\ref{sec:kp}.

\section{Summary}
\label{sec:summary}

We have investigated short-range interactions of $D^0D^0$, $K^0K^0$, and $\ds$ pairs in isovector channels without valence quark-antiquark annihilation. The leading contact strengths are obtained from the same constituent-quark-interchange interaction without introducing or readjusting quark-model parameters. In both charmed-meson systems the light-light color-magnetic contribution dominates the contact strength and survives in the heavy-quark limit of the model, whereas the mixed light-strange contribution dominates for the kaon pair. The independence of the leading contact constants from the meson wave-function size parameter follows from the zero-momentum limit of the overlap factors in the model.

For $D^0D^0$, the contact interaction gives a scattering length of $0.255~\mathrm{fm}$, and the inclusion of the two-pion-exchange contribution reduces it only to $0.246~\mathrm{fm}$. The latter value agrees with the recent lattice QCD result of Ref.~\cite{ShiDD2026}, without having been fitted to it, although the central values of the effective range differ. In the $K^0K^0$ system the contact strength is about twice as large, but the smaller reduced mass leads to a scattering length of $0.156~\mathrm{fm}$ with the contact interaction alone and a weaker suppression of the correlation function. In both systems the effect of the interaction is enhanced for smaller emission sources.

For the vector pair $\ds$, we combine the quark-interchange contact potential with one-pion exchange in the $I=1$, $J^P=0^+$ channel. The contact repulsion dominates over the pion-exchange attraction, yielding scattering lengths of $a_0^S=0.216~\mathrm{fm}$ in the pure ${}^1S_0$ channel and $a_0^{SD}=0.205~\mathrm{fm}$ when the tensor coupling to the ${}^5D_0$ wave is included. Treating the other total-angular-momentum channels as noninteracting, we find that the threshold correlation decreases from the free value $4/3$ to $1.274$, $1.295$, and $1.305$ for Gaussian source radii $R=1.0$, $1.5$, and $2.0~\mathrm{fm}$, respectively. Tensor mixing changes these values by at most $0.002$. Independently varying the contact and pion-exchange cutoffs by $\pm10\%$ gives coupled-channel scattering lengths between $0.185$ and $0.226~\mathrm{fm}$. Within the regularization choices examined, the suppression of the correlation function is therefore robust, although the cutoff variation alone does not represent the full theoretical uncertainty.

The sensitivity of femtoscopic correlations to short-range interactions does not imply that the spatial structure of the short-range potential can be determined uniquely. Short-distance dynamics affects the correlation function through its influence on the on-shell scattering amplitude and, within a specified interaction and source prescription, through the scattering wave function at small separations. The latter dependence must be interpreted with care, since the interaction and the source operator must be defined consistently~\cite{Epelbaum2026}. Nevertheless, when the emission source and the long-range components of the interaction are sufficiently constrained, systematic discrepancies between measured correlation functions and predictions based on quantum statistics and long-range interactions alone can provide evidence for missing short-range contributions. The present results quantify the expected effects of such contributions when their strengths are estimated independently from constituent-quark dynamics.

A quantitative description of unpolarized $\ds$ correlations for comparison with future open-charm femtoscopy data requires an extension to the $J^P=2^+$ channel (with the ${}^5S_2$ component carrying a statistical weight of $5/9$), as well as an assessment of the effects of coupling to $D^0D^0$ and of the finite $D^{*0}$ decay width. Subject to these limitations, the calculated correlations provide a basis for testing the spin and flavor dependence of the proposed short-range interaction.

\begin{acknowledgments}
This work was supported in part by Funda\c{c}\~ao de Amparo \`a Pesquisa do Estado de S{\~a}o Paulo~(FAPESP), Grants Nos.~2022/05505-2~(I.M.S), 2025/01276-7~(H-H.M), and~2018/25225-9 (S.S.P and G.K.), Conselho Nacional de Desenvolvimento Cient{\'i}fico e Tecnol{\'o}gico (CNPq), grant No.~309262/2019-4 (G.K.), and the National Natural Science Foundation of China, grant No.~12505106 (H-H.M).
\end{acknowledgments}

\appendix*
\section{Constituent-quark-interchange potentials}
\label{app:contact}

In the constituent-quark-interchange model~\cite{BarnesSwanson1992,BarnesSwansonWeinstein1992,SilverioThesis2021}, the spin-singlet ($S = 0$) hyperfine interaction kernel for two identical heavy-light vector mesons takes the form
\begin{equation}
 V_q^{D^*D^*} = \frac{\alpha_s}{\pi^2}\left[
 \frac{4(E_1 + E_3)}{81\sqrt{3}\,m_q m_Q}
 +\frac{5E_5}{54m_q^2} + \frac{5E_6}{54m_Q^2}\right].
\end{equation}
With the quark-mass ratio $\eta = m_Q/(m_q + m_Q) = 0.835$ and harmonic-oscillator size parameter $b = 383.5~\mathrm{MeV}$ from Ref.~\cite{SilverioThesis2021}, the Gaussian overlap functions read:
\begin{align}
 E_1 &= \exp[-(c_1 p^2 + c_2 p'^2 + c_3 p p' z)/(3b^2)],\nonumber\\
 E_3 &= \exp[-(c_2 p^2 + c_1 p'^2 + c_3 p p' z)/(3b^2)],\nonumber\\
 E_5 &= \exp[-\eta^2(p^2 + p'^2 - 2p p' z)/(2b^2)],\nonumber\\
 E_6 &= \exp[-(1 - \eta)^2(p^2 + p'^2 + 2p p' z)/(2b^2)],
\end{align}
where $c_1 = 1 - 3\eta + 3\eta^2$, $c_2 = 1 - \eta + \eta^2$, and $c_3 = 2(1 - 2\eta)$. This is the pair potential, without the factor $2$ from the symmetrization of identical bosons. At small external momenta $p, p' = \mathcal{O}(Q)$, each overlap function expands as $E_i = 1 + \mathcal{O}(Q^2)$, and terms linear in $z$ vanish under the $S$-wave average $\langle F\rangle_S$. Thus, multiplying by $2\pi^2$ gives the contact constant $C_0^{D^*D^*}$ in Eq.~\eqref{eq:C0}, while the dependence on $b$ and the explicit dependence on $\eta$ through the overlap factors enter only at $\mathcal{O}(Q^2)$ and higher orders. In this model, the normalized overlaps therefore do not resolve the spatial extent of the mesons at leading order in the external momenta. The constituent masses still enter the contact constant through the hyperfine interaction itself. Finite-size effects from the overlap factors are encoded in higher-derivative contact operators in a low-momentum expansion.

For two pseudoscalar mesons, the same model gives the pair potential
\begin{equation}
 V_q^{DD} = \frac{\alpha_s}{\pi^2}\left[
 \frac{4(E_1 + E_3)}{27\sqrt{3}\,m_q m_Q}
 +\frac{E_5}{18m_q^2} + \frac{E_6}{18m_Q^2}\right],\label{eq:Vq}
\end{equation}
also without the factor $2$. Its value at $p = p' = 0$, multiplied by $2\pi^2$, gives Eq.~\eqref{eq:C1}. For $K^0K^0$, $m_Q$ is replaced by $m_s$ and $b = 337~\mathrm{MeV}$, which gives $\eta = 0.625$ and Eq.~\eqref{eq:CKK}.

\bibliography{references_DD}

@article{DiasdeDeus:1978gv,
    author = "Dias de Deus, Jorge and Ribeiro, Jose Emilio",
    title = "{Phenomenology of Low-energy Scattering in the Framework of {QCD}}",
    reportNumber = "PRINT-79-0601 (CFMC,-LISBON)",
    doi = "10.1103/PhysRevD.21.1251",
    journal = "Phys. Rev. D",
    volume = "21",
    pages = "1251--1254",
    year = "1980"
}

@article{Ribeiro:1978gx,
    author = "Ribeiro, J. E. Tavares",
    title = "{Microscopic Calculation of the Repulsive Core in the Elastic Nucleon Nucleon Scattering}",
    reportNumber = "CFMC-E-6-78",
    doi = "10.1007/BF01546954",
    journal = "Z. Phys. C",
    volume = "5",
    pages = "27",
    year = "1980"
}

@article{Oka:1980ax,
    author = "Oka, M. and Yazaki, K.",
    title = "{Nuclear Force in a Quark Model}",
    doi = "10.1016/0370-2693(80)90046-5",
    journal = "Phys. Lett. B",
    volume = "90",
    pages = "41--44",
    year = "1980"
}

@article{Valcarce:2005em,
    author = "Valcarce, A. and Garcilazo, H. and Fernandez, F. and Gonzalez, P.",
    title = "{Quark-model study of few-baryon systems}",
    eprint = "hep-ph/0502173",
    archivePrefix = "arXiv",
    doi = "10.1088/0034-4885/68/5/R01",
    journal = "Rept. Prog. Phys.",
    volume = "68",
    pages = "965--1042",
    year = "2005"
}

@article{Wiedemann1999,
    author = "Wiedemann, Urs Achim and Heinz, Ulrich W.",
    title = "{Particle interferometry for relativistic heavy ion collisions}",
    eprint = "nucl-th/9901094",
    archivePrefix = "arXiv",
    reportNumber = "CU-TP-931, CERN-TH-99-15",
    doi = "10.1016/S0370-1573(99)00032-0",
    journal = "Phys. Rept.",
    volume = "319",
    pages = "145--230",
    year = "1999"
}

@article{Lisa2005,
    author = "Lisa, Michael Annan and Pratt, Scott and Soltz, Ron and Wiedemann, Urs",
    title = "{Femtoscopy in relativistic heavy ion collisions}",
    eprint = "nucl-ex/0505014",
    archivePrefix = "arXiv",
    doi = "10.1146/annurev.nucl.55.090704.151533",
    journal = "Ann. Rev. Nucl. Part. Sci.",
    volume = "55",
    pages = "357--402",
    year = "2005"
}

@article{Lednicky2006,
    author = "Lednick{\'y}, R.",
    editor = "Csorgo, T. and Levai, P. and David, G. and Papp, G.",
    title = "{Correlation femtoscopy}",
    eprint = "nucl-th/0510020",
    archivePrefix = "arXiv",
    doi = "10.1016/j.nuclphysa.2006.06.040",
    journal = "Nucl. Phys. A",
    volume = "774",
    pages = "189--198",
    year = "2006"
}

@article{Koonin1977,
    author = "Koonin, S. E.",
    title = "{Proton Pictures of High-Energy Nuclear Collisions}",
    doi = "10.1016/0370-2693(77)90340-9",
    journal = "Phys. Lett. B",
    volume = "70",
    pages = "43--47",
    year = "1977"
}

@article{Pratt1986,
    author = "Pratt, S.",
    title = "{Pion Interferometry of Quark-Gluon Plasma}",
    doi = "10.1103/PhysRevD.33.1314",
    journal = "Phys. Rev. D",
    volume = "33",
    pages = "1314--1327",
    year = "1986"
}

@article{ALICE2020,
    author = "Acharya, Shreyasi and others",
    collaboration = "ALICE",
    title = "{Unveiling the strong interaction among hadrons at the LHC}",
    eprint = "2005.11495",
    archivePrefix = "arXiv",
    primaryClass = "nucl-ex",
    reportNumber = "CERN-EP-2020-091",
    doi = "10.1038/s41586-020-3001-6",
    journal = "Nature",
    volume = "588",
    pages = "232--238",
    year = "2020",
    note = "[Erratum: Nature 590, E13 (2021)]"
}

@article{ALICEpD2022,
    author = "Acharya, Shreyasi and others",
    collaboration = "ALICE",
    title = "{First study of the two-body scattering involving charm hadrons}",
    eprint = "2201.05352",
    archivePrefix = "arXiv",
    primaryClass = "nucl-ex",
    reportNumber = "CERN-EP-2022-006",
    doi = "10.1103/PhysRevD.106.052010",
    journal = "Phys. Rev. D",
    volume = "106",
    number = "5",
    pages = "052010",
    year = "2022"
}

@article{ALICECharm2024,
    author = "Acharya, Shreyasi and others",
    collaboration = "ALICE",
    title = "{Studying the interaction between charm and light-flavor mesons}",
    eprint = "2401.13541",
    archivePrefix = "arXiv",
    primaryClass = "nucl-ex",
    reportNumber = "CERN-EP-2024-013",
    doi = "10.1103/PhysRevD.110.032004",
    journal = "Phys. Rev. D",
    volume = "110",
    number = "3",
    pages = "032004",
    year = "2024"
}

@article{Guo2018,
    author = "Guo, Feng-Kun and Hanhart, Christoph and Mei{\ss}ner, Ulf-G. and Wang, Qian and Zhao, Qiang and Zou, Bing-Song",
    title = "{Hadronic molecules}",
    eprint = "1705.00141",
    archivePrefix = "arXiv",
    primaryClass = "hep-ph",
    doi = "10.1103/RevModPhys.90.015004",
    journal = "Rev. Mod. Phys.",
    volume = "90",
    number = "1",
    pages = "015004",
    year = "2018",
    note = "[Erratum: Rev. Mod. Phys. 94, 029901 (2022)]"
}

@article{LHCb2022,
    author = "Aaij, Roel and others",
    collaboration = "LHCb",
    title = "{Observation of an exotic narrow doubly charmed tetraquark}",
    eprint = "2109.01038",
    archivePrefix = "arXiv",
    primaryClass = "hep-ex",
    reportNumber = "CERN-EP-2021-165, LHCb-PAPER-2021-031",
    doi = "10.1038/s41567-022-01614-y",
    journal = "Nature Phys.",
    volume = "18",
    number = "7",
    pages = "751--754",
    year = "2022"
}

@article{Kamiya2022,
    author = "Kamiya, Yuki and Hyodo, Tetsuo and Ohnishi, Akira",
    title = "{Femtoscopic study on $DD^*$ and $D\bar{D}^*$ interactions for $T_{cc}$ and X(3872)}",
    eprint = "2203.13814",
    archivePrefix = "arXiv",
    primaryClass = "hep-ph",
    reportNumber = "YITP-22-26, RIKEN-iTHEMS-Report-22",
    doi = "10.1140/epja/s10050-022-00782-y",
    journal = "Eur. Phys. J. A",
    volume = "58",
    number = "7",
    pages = "131",
    year = "2022"
}

@article{Vidana2023,
    author = "Vida{\~n}a, I. and Feijoo, A. and Albaladejo, M. and Nieves, J. and Oset, E.",
    title = "{Femtoscopic correlation function for the $T_{cc}(3875)^+$ state}",
    eprint = "2303.06079",
    archivePrefix = "arXiv",
    primaryClass = "hep-ph",
    doi = "10.1016/j.physletb.2023.138201",
    journal = "Phys. Lett. B",
    volume = "846",
    pages = "138201",
    year = "2023"
}

@article{Albaladejo2025,
    author = "Albaladejo, M. and Feijoo, A. and Vida{\~n}a, I. and Nieves, J. and Oset, E.",
    title = "{Inverse problem in femtoscopic correlation functions: the $T_{cc}(3875)^+$ state}",
    eprint = "2307.09873",
    archivePrefix = "arXiv",
    primaryClass = "hep-ph",
    doi = "10.1140/epja/s10050-025-01650-1",
    journal = "Eur. Phys. J. A",
    volume = "61",
    number = "8",
    pages = "187",
    year = "2025"
}

@article{Ge2026,
    author = "Ge, Duo-Lun and Liu, Zhi-Wei and Geng, Li-Sheng",
    title = "{$DD^*$ correlation functions in deciphering the nature of $T_{cc}(3875)^+$}",
    eprint = "2603.24980",
    archivePrefix = "arXiv",
    primaryClass = "hep-ph",
    doi = "10.1103/xgks-ft1w",
    journal = "Phys. Rev. D",
    volume = "114",
    number = "1",
    pages = "014054",
    year = "2026"
}

@misc{Shi2026,
    author = "Shi, Pan-Pan and Albaladejo, Miguel and Guo, Feng-Kun and Nieves, Juan",
    title = "{A femtoscopic tale of two $C$-parities: the $Z_c(3900)$ and the isovector partner of the $X(3872)$}",
    eprint = "2608.01237",
    archivePrefix = "arXiv",
    primaryClass = "hep-ph",
    year = "2026"
}

@article{Neubert1994,
    author = "Neubert, Matthias",
    title = "{Heavy quark symmetry}",
    eprint = "hep-ph/9306320",
    archivePrefix = "arXiv",
    reportNumber = "SLAC-PUB-6263",
    doi = "10.1016/0370-1573(94)90091-4",
    journal = "Phys. Rept.",
    volume = "245",
    pages = "259--396",
    year = "1994"
}

@article{Wise1992,
    author = "Wise, Mark B.",
    title = "{Chiral perturbation theory for hadrons containing a heavy quark}",
    reportNumber = "CALT-68-1765",
    doi = "10.1103/PhysRevD.45.R2188",
    journal = "Phys. Rev. D",
    volume = "45",
    number = "7",
    pages = "R2188",
    year = "1992"
}

@article{BurdmanDonoghue1992,
    author = "Burdman, Gustavo and Donoghue, John F.",
    title = "{Union of chiral and heavy quark symmetries}",
    reportNumber = "UMHEP-365",
    doi = "10.1016/0370-2693(92)90068-F",
    journal = "Phys. Lett. B",
    volume = "280",
    pages = "287--291",
    year = "1992"
}

@article{Casalbuoni1997,
    author = "Casalbuoni, R. and Deandrea, A. and Di Bartolomeo, N. and Gatto, Raoul and Feruglio, F. and Nardulli, G.",
    title = "{Phenomenology of heavy meson chiral Lagrangians}",
    eprint = "hep-ph/9605342",
    archivePrefix = "arXiv",
    reportNumber = "UGVA-DPT-1996-05-928, BARI-TH-96-237",
    doi = "10.1016/S0370-1573(96)00027-0",
    journal = "Phys. Rept.",
    volume = "281",
    pages = "145--238",
    year = "1997"
}

@article{Ohkoda2012,
    author = "Ohkoda, S. and Yamaguchi, Y. and Yasui, S. and Sudoh, K. and Hosaka, A.",
    title = "{Exotic mesons with double charm and bottom flavor}",
    eprint = "1202.0760",
    archivePrefix = "arXiv",
    primaryClass = "hep-ph",
    doi = "10.1103/PhysRevD.86.034019",
    journal = "Phys. Rev. D",
    volume = "86",
    pages = "034019",
    year = "2012"
}

@article{AlFiky2006,
    author = "AlFiky, Mohammad T. and Gabbiani, Fabrizio and Petrov, Alexey A.",
    title = "{X(3872): Hadronic molecules in effective field theory}",
    eprint = "hep-ph/0506141",
    archivePrefix = "arXiv",
    reportNumber = "WSU-HEP-0502",
    doi = "10.1016/j.physletb.2006.07.069",
    journal = "Phys. Lett. B",
    volume = "640",
    pages = "238--245",
    year = "2006"
}

@article{WangMeng2023,
    author = "Wang, Bo and Meng, Lu",
    title = "{Revisiting the $DD^*$ chiral interactions with the local momentum-space regularization up to the third order and the nature of $T_{cc}^+$}",
    eprint = "2212.08447",
    archivePrefix = "arXiv",
    primaryClass = "hep-ph",
    doi = "10.1103/PhysRevD.107.094002",
    journal = "Phys. Rev. D",
    volume = "107",
    number = "9",
    pages = "094002",
    year = "2023"
}

@article{BarnesSwanson1992,
    author = "Barnes, Ted and Swanson, E. S.",
    title = "{A Diagrammatic approach to meson meson scattering in the nonrelativistic quark potential model}",
    reportNumber = "MIT-CTP-2026, ORNL-CCIP-91-23, UTK-91-08",
    doi = "10.1103/PhysRevD.46.131",
    journal = "Phys. Rev. D",
    volume = "46",
    pages = "131--159",
    year = "1992"
}

@article{Hadjimichef1998,
    author = "Hadjimichef, D. and Krein, G. and Szpigel, S. and da Veiga, J. S.",
    title = "{Mapping of composite hadrons into elementary hadrons and effective hadronic Hamiltonians}",
    eprint = "hep-ph/9805459",
    archivePrefix = "arXiv",
    doi = "10.1006/aphy.1998.5825",
    journal = "Annals Phys.",
    volume = "268",
    pages = "105--148",
    year = "1998"
}

@article{Silverio2022,
    author = "Silv{\'e}rio, Isabela Maietto and Padula, Sandra S. and Krein, Gast{\~a}o I.",
    title = "{Study of $D^0$ meson interactions via femtoscopic correlations}",
    eprint = "2110.15455",
    archivePrefix = "arXiv",
    primaryClass = "hep-ph",
    doi = "10.21468/SciPostPhysProc.10.019",
    journal = "SciPost Phys. Proc.",
    volume = "10",
    pages = "019",
    year = "2022"
}

@article{Mihaylov2018,
    author = "Mihaylov, D. L. and Mantovani Sarti, V. and Arnold, O. W. and Fabbietti, L. and Hohlweger, B. and Mathis, A. M.",
    title = {{A femtoscopic Correlation Analysis Tool using the Schr{\"o}dinger equation (CATS)}},
    eprint = "1802.08481",
    archivePrefix = "arXiv",
    primaryClass = "hep-ph",
    doi = "10.1140/epjc/s10052-018-5859-0",
    journal = "Eur. Phys. J. C",
    volume = "78",
    number = "5",
    pages = "394",
    year = "2018"
}

@article{Haidenbauer2019,
    author = "Haidenbauer, J.",
    title = "{Coupled-channel effects in hadron{\textendash}hadron correlation functions}",
    eprint = "1808.05049",
    archivePrefix = "arXiv",
    primaryClass = "hep-ph",
    doi = "10.1016/j.nuclphysa.2018.10.090",
    journal = "Nucl. Phys. A",
    volume = "981",
    pages = "1--16",
    year = "2019"
}

@article{Murase2025,
    author = "Murase, Koichi and Hyodo, Tetsuo",
    title = "{Higher partial waves in femtoscopy}",
    eprint = "2411.08541",
    archivePrefix = "arXiv",
    primaryClass = "nucl-th",
    doi = "10.1016/j.jspc.2024.100017",
    journal = "J. Subatomic Part. Cosmol.",
    volume = "3",
    pages = "100017",
    year = "2025"
}

@misc{MuraseRegularized2025,
    author = "Murase, Koichi and Hyodo, Tetsuo",
    title = "{Regularized {Lednick\'y-Lyuboshitz} formula for higher partial waves in femtoscopy}",
    eprint = "2509.22844",
    archivePrefix = "arXiv",
    primaryClass = "nucl-th",
    reportNumber = "RIKEN-iTHEMS-Report-25",
    year = "2025"
}

@article{LiuXie2026,
    author = "Liu, Si-Wei and Xie, Ju-Jun",
    title = "{Femtoscopic Correlation Functions for General Partial Waves: Application to the {\ensuremath{\Lambda}}(1520) Resonance}",
    eprint = "2601.22695",
    archivePrefix = "arXiv",
    primaryClass = "hep-ph",
    doi = "10.1088/0256-307X/43/5/050202",
    journal = "Chin. Phys. Lett.",
    volume = "43",
    number = "5",
    pages = "050202",
    year = "2026"
}

@article{Albaladejo2024,
    author = "Albaladejo, M. and Feijoo, A. and Nieves, J. and Oset, E. and Vida{\~n}a, I.",
    title = "{Femtoscopy correlation functions and mass distributions from production experiments}",
    eprint = "2410.08880",
    archivePrefix = "arXiv",
    primaryClass = "hep-ph",
    doi = "10.1103/PhysRevD.110.114052",
    journal = "Phys. Rev. D",
    volume = "110",
    number = "11",
    pages = "114052",
    year = "2024"
}

@misc{YuanLiu2026,
    author = "Yuan, Qi-Wei and Liu, Ming-Zhu",
    title = "{Femtoscopic correlation functions between the lightest charmed hadrons}",
    eprint = "2610.28021",
    archivePrefix = "arXiv",
    primaryClass = "hep-ph",
    year = "2026"
}

@article{Haftel1970,
    author = "Haftel, Michael I. and Tabakin, Frank",
    title = "{Nuclear saturation and the smoothness of nucleon-nucleon potentials}",
    reportNumber = "PRINT-70-1884",
    doi = "10.1016/0375-9474(70)90047-3",
    journal = "Nucl. Phys. A",
    volume = "158",
    pages = "1--42",
    year = "1970"
}

@mastersthesis{SilverioThesis2021,
    author = "Silv{\'e}rio, Isabela Maietto",
    title = "{Femtoscopic studies of $D^0D^0$ and $\bar{D}^0\bar{D}^0$ correlations}",
    school = "Universidade Estadual Paulista, Instituto de F{\'\i}sica Te{\'o}rica",
    year = "2021"
}

@article{Li2013,
    author = "Li, Ning and Sun, Zhi-Feng and Liu, Xiang and Zhu, Shi-Lin",
    title = "{Coupled-channel analysis of the possible $D^{(*)}D^{(*)}, \overline{B}^{(*)}\overline{B}^{(*)}$ and $D^{(*)}\overline{B}^{(*)}$ molecular states}",
    eprint = "1211.5007",
    archivePrefix = "arXiv",
    primaryClass = "hep-ph",
    doi = "10.1103/PhysRevD.88.114008",
    journal = "Phys. Rev. D",
    volume = "88",
    number = "11",
    pages = "114008",
    year = "2013"
}

@article{Zhao2026,
    author = "Zhao, Jiaxing and Song, Taesoo and Bratkovskaya, Elena and Aichelin, Joerg",
    title = "{Accessing exotic hadronic states via charmed-meson femtoscopy in relativistic heavy-ion collisions}",
    eprint = "2605.31527",
    archivePrefix = "arXiv",
    primaryClass = "nucl-th",
    doi = "10.1103/8tx7-w52f",
    journal = "Phys. Rev. C",
    volume = "114",
    number = "5",
    pages = "054905",
    year = "2026"
}

@article{Molina2010,
    author = "Molina, R. and Branz, T. and Oset, E.",
    title = "{A new interpretation for the $D^*_{s2}(2573)$ and the prediction of novel exotic charmed mesons}",
    eprint = "1005.0335",
    archivePrefix = "arXiv",
    primaryClass = "hep-ph",
    doi = "10.1103/PhysRevD.82.014010",
    journal = "Phys. Rev. D",
    volume = "82",
    pages = "014010",
    year = "2010"
}

@article{Dai2022,
    author = "Dai, L. R. and Molina, R. and Oset, E.",
    title = "{Prediction of new $T_{cc}$ states of $D^*D^*$ and $D_s^*D^*$ molecular nature}",
    eprint = "2110.15270",
    archivePrefix = "arXiv",
    primaryClass = "hep-ph",
    doi = "10.1103/PhysRevD.105.016029",
    journal = "Phys. Rev. D",
    volume = "105",
    number = "1",
    pages = "016029",
    year = "2022",
    note = "[Erratum: Phys. Rev. D 106, 099902 (2022)]"
}

@article{Lednicky1982,
    author = "Lednick{\'y}, R. and Lyuboshits, V. L.",
    title = "{Final State Interaction Effect on Pairing Correlations Between Particles with Small Relative Momenta}",
    reportNumber = "JINR-E2-81-453",
    journal = "Sov. J. Nucl. Phys.",
    volume = "35",
    pages = "770--778",
    year = "1982"
}

@article{Ikeda2014,
    author = "Ikeda, Yoichi and Charron, Bruno and Aoki, Sinya and Doi, Takumi and Hatsuda, Tetsuo and Inoue, Takashi and Ishii, Noriyoshi and Murano, Keiko and Nemura, Hidekatsu and Sasaki, Kenji",
    title = "{Charmed tetraquarks $T_{cc}$ and $T_{cs}$ from dynamical lattice QCD simulations}",
    eprint = "1311.6214",
    archivePrefix = "arXiv",
    primaryClass = "hep-lat",
    reportNumber = "RIKEN-QHP-105, YITP-13-119",
    doi = "10.1016/j.physletb.2014.01.002",
    journal = "Phys. Lett. B",
    volume = "729",
    pages = "85--90",
    year = "2014"
}

@article{Chen2022,
    author = "Chen, Siyang and Shi, Chunjiang and Chen, Ying and Gong, Ming and Liu, Zhaofeng and Sun, Wei and Zhang, Renqiang",
    title = "{$T_{cc}^+(3875)$ relevant $DD^*$ scattering from $N_f = 2$ lattice QCD}",
    eprint = "2206.06185",
    archivePrefix = "arXiv",
    primaryClass = "hep-lat",
    doi = "10.1016/j.physletb.2022.137391",
    journal = "Phys. Lett. B",
    volume = "833",
    pages = "137391",
    year = "2022"
}

@article{ALICESource2020,
    author = "Acharya, Shreyasi and others",
    collaboration = "ALICE",
    title = "{Search for a common baryon source in high-multiplicity pp collisions at the LHC}",
    eprint = "2004.08018",
    archivePrefix = "arXiv",
    primaryClass = "nucl-ex",
    reportNumber = "CERN-EP-2020-053",
    doi = "10.1016/j.physletb.2020.135849",
    journal = "Phys. Lett. B",
    volume = "811",
    pages = "135849",
    year = "2020",
    note = "[Erratum: Phys. Lett. B 861, 139233 (2025)]"
}

@article{CLEO2001,
    author = "Ahmed, S. and others",
    collaboration = "CLEO",
    title = "{First measurement of $\Gamma(D^{*+})$}",
    eprint = "hep-ex/0108013",
    archivePrefix = "arXiv",
    reportNumber = "CLNS-01-1740",
    doi = "10.1103/PhysRevLett.87.251801",
    journal = "Phys. Rev. Lett.",
    volume = "87",
    pages = "251801",
    year = "2001"
}

@article{IsgurWise1989,
    author = "Isgur, Nathan and Wise, Mark B.",
    title = "{Weak Decays of Heavy Mesons in the Static Quark Approximation}",
    reportNumber = "UTPT-89-27, CALT-68-1585",
    doi = "10.1016/0370-2693(89)90566-2",
    journal = "Phys. Lett. B",
    volume = "232",
    pages = "113--117",
    year = "1989"
}

@article{Yan1992,
    author = "Yan, Tung-Mow and Cheng, Hai-Yang and Cheung, Chi-Yee and Lin, Guey-Lin and Lin, Y. C. and Yu, Hoi-Lai",
    title = "{Heavy quark symmetry and chiral dynamics}",
    reportNumber = "CLNS-92-1138, IP-ASTP-03-92",
    doi = "10.1103/PhysRevD.46.1148",
    journal = "Phys. Rev. D",
    volume = "46",
    pages = "1148--1164",
    year = "1992",
    note = "[Erratum: Phys. Rev. D 55, 5851 (1997)]"
}

@article{PDG2026,
    author = "Takahashi, F. and others",
    collaboration = "Particle Data Group",
    title = "{Review of Particle Physics}",
    doi = "10.1142/S0217751X26300115",
    journal = "Int. J. Mod. Phys. A",
    volume = "41",
    number = "22",
    pages = "2630011",
    year = "2026"
}

@article{HaidenbauerKreinPeixoto2020,
    author = "Haidenbauer, J. and Krein, G. and Peixoto, T. C.",
    title = "{Femtoscopic correlations and the $\Lambda_c N$ interaction}",
    eprint = "2004.08136",
    archivePrefix = "arXiv",
    primaryClass = "nucl-th",
    doi = "10.1140/epja/s10050-020-00190-0",
    journal = "Eur. Phys. J. A",
    volume = "56",
    number = "7",
    pages = "184",
    year = "2020"
}

@article{HaidenbauerKrein2018,
    author = "Haidenbauer, J. and Krein, G.",
    title = "{Scattering of charmed baryons on nucleons}",
    eprint = "1711.06470",
    archivePrefix = "arXiv",
    primaryClass = "hep-ph",
    doi = "10.1140/epja/i2018-12638-7",
    journal = "Eur. Phys. J. A",
    volume = "54",
    number = "11",
    pages = "199",
    year = "2018"
}

@book{ManoharWise2000,
    author = "Manohar, Aneesh V. and Wise, Mark B.",
    title = "{Heavy Quark Physics}",
    publisher = "Cambridge University Press",
    doi = "10.1017/9781009402125",
    year = "2000"
}

@book{SchererSchindler2012,
    author = "Scherer, Stefan and Schindler, Matthias R.",
    title = "{A Primer for Chiral Perturbation Theory}",
    series = "Lect. Notes Phys.",
    publisher = "Springer",
    doi = "10.1007/978-3-642-19254-8",
    volume = "830",
    year = "2012"
}

@article{BarnesSwansonWeinstein1992,
    author = "Barnes, Ted and Swanson, E. S. and Weinstein, John D.",
    title = "{$I = 3/2$ $K\pi$ scattering in the nonrelativistic quark potential model}",
    eprint = "hep-ph/9207251",
    archivePrefix = "arXiv",
    doi = "10.1103/PhysRevD.46.4868",
    journal = "Phys. Rev. D",
    volume = "46",
    pages = "4868--4872",
    year = "1992"
}

@article{ALICEKsKs2012,
    author = "Abelev, Betty and others",
    collaboration = "ALICE",
    title = "{$K^0_s$-$K^0_s$ correlations in $pp$ collisions at $\sqrt{s}=7$ TeV from the LHC ALICE experiment}",
    eprint = "1206.2056",
    archivePrefix = "arXiv",
    primaryClass = "hep-ex",
    doi = "10.1016/j.physletb.2012.09.013",
    journal = "Phys. Lett. B",
    volume = "717",
    pages = "151--161",
    year = "2012"
}

@article{ShiDD2026,
    author = "Shi, Pan-Pan and Guo, Feng-Kun and Liu, Chuan and Liu, Liuming and Sun, Peng and Wu, Jia-Jun and Xing, Hanyang",
    title = "{Low-energy $DD$ scattering in lattice QCD}",
    eprint = "2502.07438",
    archivePrefix = "arXiv",
    primaryClass = "hep-lat",
    doi = "10.1103/6xsx-ldwc",
    journal = "Phys. Rev. D",
    volume = "114",
    number = "3",
    pages = "034505",
    year = "2026"
}

@phdthesis{SzpigelThesis1995,
    author = "Szpigel, S{\'e}rgio",
    title = "{Intera{\c{c}}{\~a}o m{\'e}son-m{\'e}son no formalismo Fock-Tani}",
    school = "Universidade de S{\~a}o Paulo",
    year = "1995"
}

@article{Yamaguchi2020,
    author = "Yamaguchi, Yasuhiro and Hosaka, Atsushi and Takeuchi, Sachiko and Takizawa, Makoto",
    title = "{Heavy hadronic molecules with pion exchange and quark core couplings: a guide for practitioners}",
    eprint = "1908.08790",
    archivePrefix = "arXiv",
    primaryClass = "hep-ph",
    doi = "10.1088/1361-6471/ab72b0",
    journal = "J. Phys. G",
    volume = "47",
    number = "5",
    pages = "053001",
    year = "2020"
}

@article{TakahashiKanadaEnyo2010,
    author = "Takahashi, Toru T. and Kanada-En'yo, Yoshiko",
    title = "{Hadron-hadron interaction from SU(2) lattice QCD}",
    eprint = "0912.0691",
    archivePrefix = "arXiv",
    primaryClass = "hep-lat",
    doi = "10.1103/PhysRevD.82.094506",
    journal = "Phys. Rev. D",
    volume = "82",
    pages = "094506",
    year = "2010"
}

@article{Inoue2010,
    author = "Inoue, Takashi and Ishii, Noriyoshi and Aoki, Sinya and Doi, Takumi and Hatsuda, Tetsuo and Ikeda, Yoichi and Murano, Keiko and Nemura, Hidekatsu and Sasaki, Kenji",
    collaboration = "HAL QCD",
    title = "{Baryon-Baryon Interactions in the Flavor SU(3) Limit from Full QCD Simulations on the Lattice}",
    eprint = "1007.3559",
    archivePrefix = "arXiv",
    primaryClass = "hep-lat",
    doi = "10.1143/PTP.124.591",
    journal = "Prog. Theor. Phys.",
    volume = "124",
    pages = "591--603",
    year = "2010"
}

@article{HaidenbauerKrein2007,
    author = "Haidenbauer, J. and Krein, G. and Mei{\ss}ner, Ulf-G. and Sibirtsev, A.",
    title = "{$\bar{D}N$ interaction from meson-exchange and quark-gluon dynamics}",
    eprint = "0704.3668",
    archivePrefix = "arXiv",
    primaryClass = "nucl-th",
    doi = "10.1140/epja/i2007-10417-3",
    journal = "Eur. Phys. J. A",
    volume = "33",
    pages = "107--117",
    year = "2007"
}

@article{FontouraKreinVizcarra2013,
    author = "Fontoura, C. E. and Krein, G. and Vizcarra, V. E.",
    title = "{$\bar{D}N$ interaction in a color-confining chiral quark model}",
    doi = "10.1103/PhysRevC.87.025206",
    journal = "Phys. Rev. C",
    volume = "87",
    pages = "025206",
    year = "2013"
}

@article{Polinder:2006zh,
    author = "Polinder, Henk and Haidenbauer, Johann and Mei{\ss}ner, Ulf-G.",
    title = "{Hyperon-nucleon interactions: A chiral effective field theory approach}",
    eprint = "nucl-th/0605050",
    archivePrefix = "arXiv",
    doi = "10.1016/j.nuclphysa.2006.09.006",
    journal = "Nucl. Phys. A",
    volume = "779",
    pages = "244--266",
    year = "2006"
}

@article{Haidenbauer:2013oca,
    author = "Haidenbauer, J. and Petschauer, S. and Kaiser, N. and Mei{\ss}ner, Ulf-G. and Nogga, A. and Weise, W.",
    title = "{Hyperon-nucleon interaction at next-to-leading order in chiral effective field theory}",
    eprint = "1304.5339",
    archivePrefix = "arXiv",
    primaryClass = "nucl-th",
    doi = "10.1016/j.nuclphysa.2013.06.008",
    journal = "Nucl. Phys. A",
    volume = "915",
    pages = "24--58",
    year = "2013"
}

@article{Epelbaum2026,
    author = "Epelbaum, Evgeny and Heihoff, Sven and Mei{\ss}ner, Ulf-G. and Tscherwon, Alexander",
    title = "{Can the strong interactions between hadrons be determined using femtoscopy?}",
    eprint = "2504.08631",
    archivePrefix = "arXiv",
    primaryClass = "nucl-th",
    doi = "10.1103/tfsb-wlsd",
    journal = "Phys. Rev. Lett.",
    volume = "136",
    pages = "212301",
    year = "2026"
}
\end{document}